\documentclass[11pt]{amsart}
\usepackage[T1]{fontenc}
\usepackage[utf8]{inputenc}
\usepackage[english]{babel}
\usepackage{amsmath, amsthm, amssymb, amsfonts, enumerate, mathrsfs, dsfont, comment, bm, mathtools}
\usepackage{algorithm}
\usepackage{algpseudocode}
\usepackage{enumitem}
\usepackage{bbm}
\usepackage{color, geometry, todonotes, indentfirst, graphicx, pdfpages}
\usepackage{fancyhdr}
\usepackage{subcaption}

\usepackage{appendix}
\usepackage[backend=biber,sorting=nyt,natbib=true,style=authoryear,uniquename=false,  maxbibnames=99]{biblatex}
\usepackage{etoolbox}
\makeatletter
\def\section{\@startsection{section}{1}%
  \z@{2.5ex plus 1ex minus .2ex}{1.5ex plus .2ex}%
  {\centering\normalfont\Large\scshape}}
\makeatother

\usepackage[colorlinks=true,linkcolor=blue,urlcolor=blue]{hyperref}

\allowdisplaybreaks

\newtheorem{theorem}{Theorem}[section]
\newtheorem{remark}[theorem]{Remark}

\newtheorem{lemma}[theorem]{Lemma}

\newtheorem{corollary}[theorem]{Corollary}

\theoremstyle{plain}

\newcommand{\N}{\mathbb{N}}

\DeclareMathOperator*{\argmin}{arg\,min}

\DeclareMathAlphabet{\mathbbold}{U}{bbold}{m}{n}

\numberwithin{equation}{section}

\newcommand{\pushright}[1]{\ifmeasuring@#1\else\omit\hfill$\displaystyle#1$\fi\ignorespaces}
\newcommand{\mail}[1]{\href{mailto:#1}{\texttt{#1}}}

\title[]{Optimal Dynamic Prevention in the classical Risk Model}

\author[J.~Klinge]{Jonathan~Klinge\textsuperscript{\MakeLowercase{a},1}}
\author[M.D.~Schmeck]{Maren~Diane~Schmeck\textsuperscript{\MakeLowercase{a},2}}
\thanks{\noindent\textsuperscript{a} Bielefeld University, Center for Mathematical Economics (IMW), Bielefeld (Germany).}
\thanks{\noindent
\noindent \textsuperscript{1} E-mail: \mail{jonathan.klinge@uni-bielefeld.de}.
\\
\noindent \textsuperscript{2} E-mail: \mail{maren.schmeck@uni-bielefeld.de}.
\\
}

\date{\today}

\numberwithin{equation}{section}

\begin{document}

\begin{abstract}
We consider a Cramér-Lundberg risk model in which an insurer can invest part of its premium income in preventive measures that reduce claim frequency and severity. In contrast to existing static models of prevention in ruin theory, the prevention level is not fixed in advance, but adjusted dynamically and it may reduce the frequency and the size of claims at the same time. In the resulting control problem we prove the existence of a prevention strategy that minimizes the ultimate probability of ruin.
Moreover, we show that this optimal strategy is of feedback type and that the associated HJB equation has a unique solution under the appropriate boundary condition. When prevention affects only claim frequency, the optimal strategy is constant, and admits an explicit characterization, which coincides with the optimal static prevention level. When prevention affects both claim frequency and claim severity, the optimal strategy is in general state-dependent. In the case of light-tailed claim size distributions, for large capital, the optimal feedback map converges under mild assumptions to the maximizer of the adjustment coefficient. Numerical examples illustrate the resulting prevention strategies and their impact on the probability of ruin.
\end{abstract} 

\maketitle

\smallskip 
{\textbf{Keywords}: Cramér-Lundberg model, Ruin theory, Prevention, Stochastic control}


\section{Introduction}
\noindent
Clay soils susceptible to shrink-swell represent a significant natural hazard in France. Due to their tendency to shrink during dry periods and swell when rehydrated, these soils can induce ground movements that can cause substantial damage to buildings, particularly to their foundations. This phenomenon, known in France as \textit{retrait-gonflement des argiles}, affects a large share of the national building stock. Estimates indicate that approximately 12 million single-family houses are located in areas with moderate or high exposure to this risk. 
\\
Preventive measures can be taken to limit soil moisture variations in the immediate vicinity of a building, for example, by installing a waterproof perimeter barrier around the house. Although such measures may involve substantial costs, they are intended to reduce, or even prevent, future claims.
\\
\\
This raises the question of under what conditions even the insurer might have an incentive to invest in these preventive measures itself, in order to prevent or reduce potential future losses. If so, the second question is to what extent this should be done.
\\
\\
Prevention differs fundamentally from classical risk-transfer mechanisms. In actuarial risk management, reinsurance is a well-established tool. By transferring part of the loss exposure to a reinsurer, an insurer can reduce surplus volatility and limit the impact of large claims, but at the cost of reinsurance premiums. Prevention, by contrast, does not transfer losses after they occur. Instead, it changes the underlying risk by actively reducing claim frequency and, potentially, claim severity. Prevention therefore creates a dynamic trade-off between expenditure and a reduction in the risk of ruin.
\\
\\
In this paper, we study this trade-off in a controlled Cramér-Lundberg risk model. The insurer receives premium income and continuously allocates part of this income to preventive measures. The surplus process is therefore affected in two ways: prevention reduces the current income available to the insurer, but it also improves the claim mechanism by lowering claim frequency and, depending on the model specification, claim severity. The insurer's objective is to choose a prevention strategy that minimizes the ultimate probability of ruin.
\\
\\
We formulate this problem as a stochastic control problem. Using dynamic programming arguments, we heuristically derive the associated Hamilton-Jacobi-Bellman equation with a suitable boundary condition for the survival probability. We then prove that this equation has a unique solution, verify that this solution is the maximal survival probability and show that the optimal prevention strategy is of feedback type. Moreover, we obtain an implicit characterization of the optimal control, which allows us to analyze how the structure of the optimal strategy depends on how prevention affects the claim process.
\\
\\
Our results show that different modeling assumptions lead to qualitatively different optimal prevention strategies. If prevention only affects claim intensity, the optimal prevention level is independent of the current surplus and can be determined explicitly. If prevention also affects claim severity, the optimal strategy is generally state-dependent. In the case of light-tailed claim sizes, we show that, for large surplus levels, the optimal feedback map converges to the prevention effort that maximizes the adjustment coefficient of the associated Cramér-Lundberg model. Finally, we illustrate the optimal prevention strategies and the corresponding ruin probabilities through numerical examples.
\\
\\
In recent years, the topic of prevention has received increasing attention in the insurance literature. \citet{ehrlich1972market} should be mentioned as the starting point and seminal paper for this body of literature. In a two-state model, they examine utility maximization when an individual has the option to invest in prevention. The topic was further developed in several papers on one-period models. In \citet{dionne1985self}, for instance, the effect of increased risk aversion on the extent of self-protection and self-insurance is examined. Other papers on one-period models include, for example, \citet{courbage2001self} and
\citet{lee1998risk}. In \citet{courbage2001self}, the findings from \citet{ehrlich1972market} are examined in light of Yaari's dual theory, according to which people subjectively distort probabilities. In \citet{lee1998risk}, measures that simultaneously reduce both the magnitude and the probability of loss are examined. 
Other important sources on optimal prevention in a one-period model are for instance \citet{courbage2013prevention} and \citet{peter2024economics}.
\\
Important references in multi-period models include \citet{courbage2012optimal},
\citet{hofmann2016self} and
\citet{huber2022comparative}.
In a two-period model, \citet{courbage2012optimal} examine how additional background risks alter the optimal level of prevention against another risk, while in \citet{hofmann2016self}, the impact of risk preferences on self-insurance and self-protection in a two-period model based on expected utility theory is analyzed. \citet{huber2022comparative} examines, in a two-period model, how greater risk aversion affects self-insurance and self-protection when the costs of prevention are incurred today and the benefits are realized later.
\\
Papers in continuous time include, among others, \citet{gauchon2020optimal},
\citet{gauchon2021optimal},
\citet{bensalem2023continuous}, \citet{brachetta2025optimal}, \citet{ceci2026self} and
\citet{chen2026self}. In \citet{gauchon2020optimal} optimal static prevention in the Cramér-Lundberg model is analyzed, when prevention reduces only the claim intensity. In \citet{gauchon2021optimal} optimal prevention investment is analyzed, where prevention only affects the intensity of large claims, while the intensity of small claims remains unaffected. \citet{bensalem2023continuous} develop a continuous-time stochastic control model in which simultaneously proportional insurance coverage and a prevention strategy that reduces the intensity of losses are chosen, while in \citet{chen2026self} extended HJB equations are used to determine time-consistent equilibrium strategies for dynamic self-protection and insurance demand in a time-inconsistent mean-variance model. As a recent development, \citet{huzhang2026} combine prevention that lowers the claim arrival intensities with reinsurance and investment, to maximize exponential utility of terminal wealth. \citet{brachetta2025optimal} study self-protection in risk models with jump clusters and \citet{ceci2026self} consider dynamic self-protection and self-insurance as two separate efforts, both under exponential utility of terminal wealth.
\\
\\
The present paper differs from these contributions in the following way. First, the prevention level is chosen dynamically, whereas in \citet{gauchon2020optimal} and \citet{gauchon2021optimal}, the insurer invests a constant part of its premium in prevention. Second, apart from \citet{ceci2026self}, the continuous-time models cited above only consider self-protection, that is, prevention that lowers the claim frequency. In our model, prevention may in addition act as self-insurance and reduce claim sizes, as in the one-period model of \citet{lee1998risk}. Third, we minimize the ruin probability of the insurer, whereas \citet{bensalem2023continuous}, \citet{brachetta2025optimal}, \citet{ceci2026self}, \citet{chen2026self} and \citet{huzhang2026} use utility-based or mean-variance criteria. These differences are reflected in our results. If prevention only lowers the claim frequency, the optimal dynamic strategy is constant and coincides with the static optimum of \citet{gauchon2020optimal}, so adjusting prevention dynamically brings no gain. This parallels the results of \citet{bensalem2023continuous} that, under exponential utility, the optimal effort is constant for a class of compound Poisson loss processes. As soon as prevention also reduces claim sizes, the optimal strategy depends in general on the surplus. Methodologically, we build on the dynamic programming approach to ruin minimization that was developed for reinsurance in \citet{schmidli2001optimal}, \citet{Hipp_Vogt_2003} and \citet{schmidli2007stochastic}. Prevention, however, is not a form of reinsurance, as it controls the claim intensity as well, which requires the thinning construction of Section $2$. Conversely, optimal proportional reinsurance, as studied in \citet{schmidli2001optimal}, is contained in our model as the special case $\lambda\equiv\lambda_0$ with properly chosen function $r$ (see Section 5).

\newpage
\label{sec:intro}
\newpage

\newpage
\section{A Model of Dynamic Prevention}

\noindent
We formulate the model.
Throughout the paper, we work on a filtered probability space
$(\Omega,\mathcal F,\mathbb F=(\mathcal F_t)_{t\geq 0},\mathbb P)$. We let $N=(N_t)_{t\geq 0}$ be a Poisson process with intensity $\lambda_0>0$, and denote its jump times by $(T_j)_{j\in\mathbb {N}}$.
\\
Let $(X_j,U_j)_{j\in\mathbb N}$ be a sequence of i.i.d. random vectors, independent of $N$, such that $X_1\sim G$, where $G$ is absolutely continuous with respect to the Lebesgue measure and $\mathbb{P}[X_1>0]=1$, with finite expectation. Here for any $j\geq 1$, $X_j$ describes the claim size of the $j$-th potential insurance claim. The random variables $(U_j)_{j\in\mathbb{N}}$ are uniformly distributed on $[0,1]$. In the model presented below, the random variables $U_j$ determine whether the associated claim persists or is prevented. We further assume that $X_j$ and $U_j$ are independent for every $j\geq 1$. To simplify the notation, we will also write simply $X$ and $U$ instead of $X_1$ and $U_1$, respectively.
\\
\\
The filtration $\mathbb {F}$ is the natural filtration generated by the marked point process
\begin{equation*}
\sum_{j\geq 1}\delta_{(T_j,X_j,U_j)}.
\end{equation*}
Without loss of generality, $(\Omega,\mathcal{F})$ is the canonical space of the marked point process. We do not complete $\mathbb{F}$, since the change of measure in Section $4$ leads to a measure that is not necessarily absolutely continuous with respect to $\mathbb{P}$ on $\mathcal{F}_{\infty}:=\sigma\left(\bigcup_{t\geq 0}\mathcal{F}_t\right)$ (see e.g. \citet{schmidli2002asymptotics}).
In particular, the mark $(X_j,U_j)$ is revealed only at time $T_j$ and is independent of the information available immediately before $T_j$, that is,
$(X_j,U_j)$ \text{is independent of }$\mathcal F_{T_j-}$.
\\
\\
A prevention strategy is an $\mathbb {F}$-predictable process $p=(p_t)_{t\geq 0}$. Consequently, the prevention level $p_{T_j}$ chosen immediately before the $j$-th potential claim may depend on all potential past claim arrivals and marks, but not on the current mark $(X_j,U_j)$ or on future information.

Furthermore we define a continuous, non-increasing and convex function
    $r(\cdot):\mathbb{R}_{\geq0}\to\mathbb{R}_{>0}$ with $r(0)=1$.
The controlled surplus process defined on $(\Omega,\mathcal{F},\mathbb{P})$ is given by
\begin{equation}\label{surplus}
    R_t^{p}=x+\int_{0}^t(c-p_s)ds-\sum_{j=1}^{N_t}I^p_j r(p_{T_j})X_j.
\end{equation}

Here $x\geq 0$ is the initial capital of the insurer, $c>\lambda_0\mathbb{E}[X_1]$ is the premium rate earned by the insurer for taking over the risk of the underlying insurance portfolio. $I^p_j$ is defined by 
\begin{equation*}
    I^p_j:=\mathds{1}_{\left\{U_j\leq \frac{\lambda(p_{T_j})}{\lambda_0}\right\}},
\end{equation*}
for $\lambda(\cdot):\mathbb{R}_{\geq0}\to\mathbb{R}_{>0}$ continuous, non-increasing and convex with $\lambda(0)=\lambda_0$. $\lambda_0$ is the intensity of the Poisson process $N$ as defined above.
The components $I_j^p$ and $r(p_{T_j})$ are interpreted in the following way. The insurer chooses an investment rate $p_s$ at time $s\geq 0$ in prevention. The investment results in a potential decrease of the claim intensity, since $\lambda(\cdot)$ is non-increasing and $\lambda(0)=\lambda_0$. Therefore the intensity of claim arrivals is thinned by the random variables $I_j^p$. Moreover due to the investment $p_s$, there might be a reduction of the claim size, since $r$ is non-increasing with $r(0)=1$. At a later stage, we will see that we can restrict the functions $\lambda$ and $r$ to the domains $[0,c)$, as the optimal prevention investment will be smaller than the total premium rate $c$. In the following, we will show how to choose the control $p$ optimally, in order to minimize the probability of ruin. The first step is to define the set $\mathcal{A}$ of admissible controls. As described above, it is evident that for applications, we need to use controls $p$ that are predictable with respect to $\mathbb{F}$, otherwise the insurer would always choose $p=0$ between claim times and $p$ maximal at the time of a claim.
We define the set $\mathcal{A}$ of admissible controls as follows
\begin{equation*}
    \mathcal{A}:=\left\{p:\Omega\times[0,\infty)\to[0,c]: p\text{ is $\mathbb{F}$-predictable}
    \right\}.
\end{equation*}
\noindent
Next we define the time of ruin, given the prevention strategy $p\in\mathcal{A}$, by the $\mathbb{F}$-stopping time 
\begin{equation*}
\tau^{p}:=\inf\{t\geq0:R_t^{p}<0\},
\end{equation*}
which is the first passage time into the negative half-space.
The corresponding probability of ruin is then given by
\begin{equation*}
    \psi^p(x):=\mathbb{P}[\tau^p<\infty|R_0^p=x].
\end{equation*}
Alternatively, we can define the probability of survival as 
\begin{equation*}
    \delta^p(x):=\mathbb{P}[\tau^p=\infty|R_0^p=x]=1-\psi^p(x).
\end{equation*}
Maximizing the survival probability is therefore equivalent to minimizing the ruin probability.
\noindent
The value function associated to the optimization problem is defined as 
\begin{equation}\label{optimizationproblem}
    \delta(x):=\sup_{p\in\mathcal{A}}\delta^p(x),
\end{equation}
for $x\geq 0$. For $x<0$ the ruin is immediate and therefore $\delta(x)=0$ for any $x<0$.

\subsection{Model Interpretation}
The interpretation of the function \(r\) is straightforward. Under an admissible prevention strategy \(p\in\mathcal{A}\), the size of a claim occurring at time \(s\geq 0\) is multiplied by \(r(p_s)\leq 1\) and is therefore reduced relative to the corresponding claim size in the absence of prevention, see \eqref{surplus}.

The interpretation of the indicator variables $I_j^p$, for $p\in\mathcal{A}$, and $j\in\mathbb{N}$, is somewhat more subtle. The random variables $(I_j^p)_{j\geq 1}$ implement a thinning of the underlying claim arrival process. The $j$-th potential claim, occurring at time $T_j$, is retained if
\begin{equation*}
U_j\leq \frac{\lambda(p_{T_j})}{\lambda_0},
\end{equation*}
and is otherwise eliminated. Thus, investment in prevention may reduce the effective number of claims. In the absence of prevention, that is, for $p\equiv 0$, the indicators are equal to one, by the fact that $\lambda(0)=\lambda_0$. In this case, the claim-counting process has the same intensity $\lambda_0$ as the underlying Poisson process $N$. For any $p\in\mathcal{A}$, we define the controlled claim-counting process by
\begin{equation}\label{claimcount}
N_t^p:=
\sum_{j=1}^{N_t}
\mathds{1}_{\left\{
U_j\leq\frac{\lambda(p_{T_j})}{\lambda_0}
\right\}},
\quad t\geq 0.
\end{equation}
To further elucidate the structure of the model introduced in \eqref{surplus}, we now characterize the intensity of $N^p$. This characterization will also play an important role in the subsequent analysis.

\begin{lemma}\label{lemmaCox}
\begin{enumerate}
\item 
Let $p:[0,\infty)\to[0,c]$ be a deterministic Borel-measurable left-continuous prevention strategy. Then $N^p$
is an inhomogeneous Poisson process with intensity function
\begin{equation*}
    t\mapsto \lambda(p_t),\quad t\geq 0.
\end{equation*}
\item More generally, for any prevention strategy $p\in\mathcal{A}$, the process $N^p$ is a counting process with predictable intensity $(\lambda(p_t))_{t\geq 0}$. Its compensator is
\begin{equation*}
    \Lambda_t^p=\int_{0}^t\lambda(p_s)ds,\quad t\geq 0
\end{equation*}
and
\begin{equation*}
    \left(N_t^p-\int_{0}^t\lambda(p_s) ds\right)_{t\geq 0}
\end{equation*}
is a martingale.
\end{enumerate}
\end{lemma}
\begin{proof}
(1) 
Let $p:[0,\infty)\to[0,c]$ be a deterministic and left-continuous prevention strategy and let $t> 0$. For $u\in\mathbb{R}$ we calculate the characteristic function of $N_t^p$. Conditioning on the jump times of $N$, we obtain 
\begin{equation*}
    \mathbb{E}\left[\exp\left({iu\sum_{j=1}^{N_t}\mathds{1}_{\left\{U_j\leq\frac{\lambda(p_{T_j})}{\lambda_0}\right\}}}\right)\right]=\mathbb{E}\left[\prod_{j=1}^{N_t}\exp\left(iu\mathds{1}_{\left\{U_j\leq\frac{\lambda(p_{T_j})}{\lambda_0}\right\}}\right)\right]
\end{equation*}
\begin{equation*}
    =\mathbb{E}\left[\mathbb{E}\left[\prod_{j=1}^{N_t}\exp\left(iu\mathds{1}_{\left\{U_j\leq\frac{\lambda(p_{T_j})}{\lambda_0}\right\}}\right)\bigg\vert N_t=k; T_1,\dots,T_{k}\right]\right].
\end{equation*}
By conditional independence, we obtain
\begin{equation*}    \mathbb{E}\left[\exp\left({iu\sum_{j=1}^{N_t}\mathds{1}_{\left\{U_j\leq\frac{\lambda(p_{T_j})}{\lambda_0}\right\}}}\right)\right]=\mathbb{E}\left[\prod_{j=1}^{k}\mathbb{E}\left[\exp\left(iu\mathds{1}_{\left\{U_j\leq\frac{\lambda(p_{T_j})}{\lambda_0}\right\}}\right)\bigg\vert N_t=k; T_1,\dots,T_{k}\right]\right].
\end{equation*}
Conditional on the jump times $T_1,\dots,T_{k}$, the indicator is a Bernoulli-distributed random variable with probability of success $\lambda(p_{T_j})/\lambda_0$. Hence we get
\begin{equation*}
    \mathbb{E}\left[\exp\left({iu\sum_{j=1}^{N_t}\mathds{1}_{\left\{U_j\leq\frac{\lambda(p_{T_j})}{\lambda_0}\right\}}}\right)\right]=\mathbb{E}\left[\prod_{j=1}^{N_t}\left\{1+\frac{\lambda(p_{T_j})}{\lambda_0}(e^{iu}-1)\right\}\right].
\end{equation*}
Now we calculate the conditional expectation of the previous expression, conditioned on $\{N_t=k\}$ for $k\in\N$. Conditional on $N_t=k$, the vector $(T_1,\dots,T_k)$ has the same distribution as the vector of order statistics $(V_{(1)},\dots,V_{(k)})$ of $k$ independent random variables $V_1,\dots,V_k$ uniformly distributed on $[0,t]$ (see for instance Example 2.1.13 in \citet{mikosch2004non}). Hence
\begin{equation}\label{charfunctionconditioned}
    \mathbb{E}\left[\prod_{j=1}^{N_t}\left\{1+\frac{\lambda(p_{T_j})}{\lambda_0}(e^{iu}-1)\right\}\bigg\vert N_t=k\right]=\mathbb{E}\left[\prod_{j=1}^k\left\{1+\frac{\lambda(p_{V_{(j)}})}{\lambda_0}(e^{iu}-1)\right\}\right].
\end{equation}
Since in \eqref{charfunctionconditioned}, $(V_i)_{i\leq k}$ are independent and the product is commutative, we get
\begin{equation*}
\mathbb{E}\left[\prod_{j=1}^{N_t}\left\{1+\frac{\lambda(p_{T_j})}{\lambda_0}(e^{iu}-1)\right\}\bigg\vert N_t=k\right]=\prod_{j=1}^k\mathbb{E}\left[\left\{1+\frac{\lambda(p_{V_{j}})}{\lambda_0}(e^{iu}-1)\right\}\right]
    =\left(1+\frac{e^{iu}-1}{t}\int_{0}^t\frac{\lambda(p_s)}{\lambda_0}ds\right)^k.
\end{equation*}
Taking expectations, we obtain
\begin{equation*}
    \mathbb{E}[\exp(iuN_t^p)]=\sum_{k=0}^\infty\mathbb{P}[N_t=k]\left(1+\frac{e^{iu}-1}{t}\int_{0}^t\frac{\lambda(p_s)}{\lambda_0}ds\right)^k=e^{-\lambda_0 t}\sum_{k=0}^{\infty}\frac{(\lambda_0 t)^k}{k!}\left(1+\frac{e^{iu}-1}{t}\int_{0}^t\frac{\lambda(p_s)}{\lambda_0}ds\right)^k
\end{equation*}
\begin{equation*}
    =e^{-\lambda_0t}\exp\left(\lambda_0t+(e^{iu}-1)\int_{0}^t\lambda(p_s)ds\right)=\exp\left((e^{iu}-1)\int_{0}^t\lambda(p_s)ds\right).
\end{equation*}
Moreover, counts of retained claims on disjoint time intervals are independent, since the underlying Poisson process has independent increments and the marks $U_j$
corresponding to distinct jump times are independent. Hence $N^p$
is an inhomogeneous Poisson process with intensity $t\mapsto\lambda(p_t)$.
\\
(2) 
Let now $p\in\mathcal{A}$. The marked Poisson random measure on $[0,\infty)\times(0,\infty)\times[0,1]$ is given by 
\begin{equation*}
    \mu(ds,dx,du):=\sum_{j\geq 1 }\delta_{(T_j,X_j,U_j)}(ds,dx,du).
\end{equation*}
Its compensator is 
\begin{equation*}
    \nu(ds,dx,du):=\lambda_0dsdG(x)du.
\end{equation*}
We denote the corresponding compensated Poisson random measure by
\begin{equation*}
    \tilde{\mu}(ds,dx,du):= \mu(ds,dx,du)-\nu(ds,dx,du).
\end{equation*}
For $p\in\mathcal{A}$ and $T>0$, we see
\begin{equation}\label{integrated compensator}
    \mathbb{E}\left[\int_{[0,T]}\int_{(0,\infty)}\int_{[0,1]} \mathds{1}_{\left\{u\leq\frac{\lambda(p_{s})}{\lambda_0}\right\}}\nu(ds,dx,du)\right]=\mathbb{E}\left[\int_{0}^T\lambda(p_{s})ds\right]\leq \lambda_0T<\infty.
\end{equation}
Hence, by Proposition 8.8 in \citet{cont2003financial},
\begin{equation*}
    \left(\int_{[0,t]}\int_{(0,\infty)}\int_{[0,1]} \mathds{1}_{\left\{u\leq\frac{\lambda(p_{s})}{\lambda_0}\right\}}\tilde{\mu}(ds,dx,du)\right)_{t\geq 0}
\end{equation*}
is a martingale. Since by construction we have
\begin{equation*}
    N_t^p=\int_{[0,t]\times(0,\infty)\times[0,1]}\mathds{1}_{\left\{u\leq\frac{\lambda(p_{s})}{\lambda_0}\right\}}\mu(ds,dx,du)
\end{equation*}
and by the same observations as in \eqref{integrated compensator}
\begin{equation*}
    \int_{[0,t]}\int_{(0,\infty)}\int_{[0,1]} \mathds{1}_{\left\{u\leq\frac{\lambda(p_{s})}{\lambda_0}\right\}}\nu(ds,dx,du)=\int_{0}^t\lambda(p_{s})ds,
\end{equation*}
it follows that 
\begin{equation*}
    \left(N_t^p-\int_{0}^t\lambda(p_{s})ds\right)_{t\geq 0}
\end{equation*}
is a martingale. Consequently 
\begin{equation*}
    \Lambda_t^p:= \int_{0}^t\lambda(p_s)ds
\end{equation*}
is the predictable compensator of $N^p$ and $N^p$ has predictable intensity process
$(\lambda(p_t))_{t\geq 0}$.
\end{proof}
\noindent
Lemma \ref{lemmaCox} shows that the constructed claim count process is a counting process with stochastic intensity $\lambda(p_{s})$ at time $s\geq 0$. Moreover the claim size of the $j$-th potential claim is given by $r(p_{T_j})X_j$ for any $j\in\mathbb{N}$. This motivates the thinning mechanism in our model. Observe that in \eqref{surplus}, $p$ jointly affects claim intensity and severity.
\begin{remark}\label{remarkruin}
    One can show in the same manner as in Lemma 2.9 in \citet{schmidli2007stochastic} that for any strategy $p\in\mathcal{A}$, on the set $\{\tau^p=\infty\}$, $R_t^p\to\infty$ for $t\to\infty$ almost surely. That is, either ruin occurs or the reserve tends to $\infty$. The argument only uses that $\lambda(p)\geq\lambda(c)>0$ and $r(p)\geq r(c)>0$ for any $p\in[0,c]$.
\end{remark}
\subsection{Heuristic Derivation of the HJB Equation}
As a first step to solve the optimization problem in \eqref{optimizationproblem}, we derive the associated Hamilton-Jacobi-Bellman (HJB) equation heuristically, that is, without justifying every step. For instance, we ignore measurability issues in the choice of the $\varepsilon$-optimal strategy $\tilde{p}$ below. This suffices for our purposes, as in Section 2.3, we show that the HJB equation has a unique solution $f$ with $f(0)=a>0$ for any $a>0$, and in Section 2.4, we verify that this solution, suitably normalized, is the value function $\delta$. Let from now on $\tilde{T}^p_1:= \inf\{T_j, j\geq 1: I^p_j=1\}$ for some strategy $p\in\mathcal{A}$. That is $\tilde{T}^p_1$ is the time of the first claim that is retained by the indicator. Moreover let $h>0$, $\varepsilon>0$ and fix a constant level $p\in[0,c]$. We write $\tilde{T}_1:=\tilde{T}_1^p$ for the corresponding constant strategy. We define a strategy $p^{(h)}$ piecewise. Let $p^{(h)}_t=p$ constant on $[0,\tilde{T}_1\wedge h]$ and $p^{(h)}_t=\tilde{p}_{t-(\tilde{T}_1\wedge h)}$ on $(\tilde{T}_1\wedge h,\infty)$, for a strategy $\tilde{p}$ with $\delta^{\tilde{p}}(R_{\tilde{T}_1\wedge h})>\delta(R_{\tilde{T}_1\wedge h})-\varepsilon$ (here $\tilde{p}$ depends on the state $R_{\tilde{T}_1\wedge h}$). Due to Lemma \ref{lemmaCox} and the definition of $p^{(h)}$, for $t\in[0,\tilde{T}_1\wedge h]$ the thinned intensity is $\lambda(p)$. We get
\begin{equation*}
    \delta(x)\geq\delta^{p^{(h)}}(x)=e^{-\lambda(p)h}\delta^{\tilde{p}}(x+(c-p)h)+\int_{0}^h\int_{0}^{(x+(c-p)t)/r(p)} \delta^{\tilde{p}}(x+(c-p)t-r(p)y)dG(y)\lambda(p)e^{-\lambda(p)t}dt.
\end{equation*}
By the $\varepsilon$-optimality of $\tilde{p}$, we can replace $\delta^{\tilde{p}}$ by the value function $\delta$, if we subtract $\varepsilon$. Since the weights in the previous add up to at most one, we obtain
\begin{equation*}
    \delta(x)\geq e^{-\lambda(p)h}\delta(x+(c-p)h)+\int_{0}^h\int_{0}^{(x+(c-p)t)/r(p)} \delta(x+(c-p)t-r(p)y)dG(y)\lambda(p)e^{-\lambda(p)t}dt-\varepsilon.
\end{equation*}
Since the presented inequality holds for any $\varepsilon>0$, we can let $\varepsilon$ tend to $0$ and get
\begin{equation*}
    \delta(x)\geq e^{-\lambda(p)h}\delta(x+(c-p)h)+\int_{0}^h\int_{0}^{(x+(c-p)t)/r(p)} \delta(x+(c-p)t-r(p)y)dG(y)\lambda(p)e^{-\lambda(p)t}dt,
\end{equation*}
which is equivalent to
\begin{align*}
    0\geq& e^{-\lambda(p)h}\frac{\delta(x+(c-p)h)-\delta(x)}{h}-\frac{1-e^{-\lambda(p)h}}{h}\delta(x)\\+&\frac{1}{h}\int_{0}^h\int_{0}^{(x+(c-p)t)/r(p)} \delta(x+(c-p)t-r(p)y)dG(y)\lambda(p)e^{-\lambda(p)t}dt.
\end{align*}
If we assume that $\delta$ is differentiable and let $h$ tend to zero, we get
\begin{align*}
    0&\geq (c-p)\delta'(x)-\lambda(p)\delta(x)+\lambda(p)\int_{0}^{x/r(p)}\delta(x-r(p)y)dG(y)\\&=(c-p)\delta'(x)-\lambda(p)\left(\delta(x)-\int_{0}^{x/r(p)}\delta(x-r(p)y)dG(y)\right).
\end{align*}
Performing the steps as before with the optimal strategy $p^*$, we obtain equality, which leads to the HJB equation
\begin{equation}\label{HJBsurvival}
    \sup_{p\in[0,c]}\left\{(c-p)\delta'(x)-\lambda(p)\left(\delta(x)-\int_{0}^{x/r(p)}\delta(x-r(p)y)dG(y)\right)\right\}=0.
\end{equation}
Assume that $\delta$ is differentiable and strictly increasing with $\delta(0)>0$ and define 
\begin{equation}\label{Adeltadefinition}
    A_{\delta}(x,p):=\delta(x)-\int_{0}^{x/r(p)}\delta(x-r(p)y)dG(y)>0, \quad \text{for all } x\geq 0, p\in[0,c].
\end{equation}
Since $G$ is continuous, \eqref{Adeltadefinition}, which is the expression in the braces in \eqref{HJBsurvival} is continuous in $p\in[0,c]$. Hence the supremum over $p\in[0,c]$ of $(c-p)\delta'(x)-\lambda(p)A_{\delta}(x,p)$ is attained. For $p=c$ the expression equals $-\lambda(c)A_{\delta}(x,c)<0$, which excludes $p=c$ for any $x\geq 0$. Hence we can take the supremum in \eqref{HJBsurvival} over $p\in[0,c)$. By dividing by $c-p$ for $p<c$ leads in the same manner as in \citet{schmidli2001optimal} and \citet{Hipp_Vogt_2003} to the equivalent equation
\begin{equation}\label{HJBnew}
\delta'(x)=\inf_{p\in[0,c)}\frac{\lambda(p)\left(\delta(x)-\int_{0}^{x/r(p)}\delta(x-r(p)y)dG(y)\right)}{c-p}.
\end{equation}
One can also formulate the HJB equation in terms of the ruin probability via
\begin{equation}\label{HJBruin}
    \inf_{p\in [0,c)}\left\{(c-p)\psi '(x)-\lambda(p)\left[\psi(x)-\int_{0}^{x/r(p)} \psi(x-r(p)y)dG(y)-\left(1-G\left(\frac{x}{r(p)}\right)\right)\right]\right\}=0.
\end{equation}
Here, $\psi(x)=1-\delta(x)$ denotes the optimal ruin probability. At this stage, however, the notation involving $\delta$ and $\psi$ is slightly anticipatory, since we have not yet established that the value function $\delta$ satisfies the HJB equation. This will be shown in Lemma \ref{lemma2.3} and Theorem \ref{Verification}.
\subsection{Solution to the HJB Equation}
We first study the HJB equation independently of the control problem and establish the existence and uniqueness of a solution with the relevant qualitative properties. If $\delta$ can indeed be characterized as a solution to \eqref{HJBnew}, then the corresponding solution should be increasing and satisfy
\begin{equation*}
    \lim_{x\to\infty}\delta(x)=1.
\end{equation*}
Equation \eqref{HJBnew} is homogeneous in the sense that, whenever $g$ is a solution, every positive scalar multiple of $g$ is also a solution. Hence, a normalization is required to obtain uniqueness.
The following lemma shows that prescribing the value at $x=0$ uniquely determines a solution to \eqref{HJBnew} and that this solution admits a finite limit as $x\to\infty$.
\begin{lemma}\label{lemma2.3}
    For any value $a>0$, there exists a unique solution $f\in C^1([0,\infty))$ to \eqref{HJBnew} (at $x=0$, $f'$ denotes the right derivative) with $f(0)=a$. Moreover, $f$ is strictly increasing and bounded. Additionally, for every $K>0$ there exists an $\eta_K\in(0,c)$ such that for all $x\in[0,K]$ the infimum in \eqref{HJBnew} is attained and every minimizer lies in $[0,c-\eta_K]$.
\end{lemma}
\begin{proof}
Recall that $G$ is continuous with $G(0)=0$ and that $\lambda$ and $r$ are continuous and non-increasing on $[0,c]$ with $\lambda\geq\lambda(c)>0$ and $0< r\leq 1$. For a continuous function $f:[0,\infty)\to\mathbb{R}$, $x\geq 0$ and $p\in[0,c]$ we set
\begin{equation}
    A_f(x,p):=f(x)-\int_{0}^{x/r(p)}f(x-r(p)y)dG(y),
\end{equation}
and $Q_f(x,p):=\lambda(p)A_f(x,p)/(c-p)$ for $p<c$, so that \eqref{HJBnew} reads $f'(x)=\inf_{p\in[0,c)}Q_f(x,p)$. By continuity of $f$ and $G$, we see that $A_f$ is continuous on $[0,\infty)\times [0,c]$. We use two further representations of $A_f$. First, by definition
\begin{equation}\label{A_f1}
    A_f(x,p)=f(x)\left(1-G\left(\frac{x}{r(p)}\right)\right)+\int_{0}^{x/r(p)}\left[f(x)-f(x-r(p)y)\right]dG(y).
\end{equation}
Second if $f$ is locally absolutely continuous with $f(0)=a$, then
\begin{equation}\label{A_f(x,p)}
    A_f(x,p)=a\left(1-G\left(\frac{x}{r(p)}\right)\right)+\int_{0}^x\left(1-G\left(\frac{x-z}{r(p)}\right)\right)f'(z)dz.
\end{equation}
First we show that $A_f$ is positive and $f$ is strictly increasing. Let therefore $f$ be locally absolutely continuous with $f(0)=a$ and $f'(x)=\inf_{p\in[0,c)}Q_f(x,p)$ for almost every $x\geq 0$. We show that
\begin{equation}
    m_f(x):=\min_{p\in[0,c]}A_f(x,p)>0\quad\text{ for all } x\geq 0.
\end{equation}
The function $m_f$ is continuous and $m_f(0)=a>0$, since $G(0)=0$. Suppose that $x_0:=\inf\{{x\geq 0}: m_f(x)\leq 0\}<\infty$. Then we have $x_0>0$, $m_f(x_0)\leq 0$ and $m_f>0$ on $[0,x_0)$. Since $\lambda(p)\geq \lambda(c)$ and $c-p\leq c$,
\begin{equation}\label{f'lowerbound}
    f'(x)\geq \frac{\lambda(c)}{c}m_f(x)>0\quad \text{ for a.e. }x\in[0,x_0).
\end{equation}
Hence $f$ is strictly increasing on $[0,x_0]$ and $f(x_0)>a>0$. Fix $p\in[0,c]$. Since $f$ is increasing on $[0,x_0]$, both terms in \eqref{A_f1} with $x=x_0$ are non-negative. If $G(x_0/r(p))<1$, the first term is positive. Otherwise $G$ has all its mass in $(0,x_0/r(p)]$, where the integrand $f(x_0)-f(x_0-r(p)y)$ is positive, so the second term is positive. Hence $A_f(x_0,p)>0$ for all $p\in[0,c]$, i.e. $m_f(x_0)>0$, which contradicts the assumption. Thus $m_f>0$ on $[0,\infty)$, and as in \eqref{f'lowerbound} we obtain $f'\geq \lambda(c)m_f/c>0$ a.e. and hence $f$ is strictly increasing.
\\
As the next step, we show that any minimizer of the right-hand side of \eqref{HJBnew} is bounded away from $c$ on bounded intervals. Therefore let $f$ be continuous with $f(0)=a$ and $m_f>0$ on $[0,\infty)$. We fix $K>0$ and set
\begin{equation}
    m_K:=\min_{x\in[0,K]}m_f(x)>0,\quad M_K:=\max_{x\in[0,K]}Q_f(x,0)<\infty
\end{equation}
and choose $\eta_K\in(0,c)$ such that $\lambda(c)m_K/\eta_K>M_K$. For $x\in[0,K]$ and $p\in(c-\eta_K,c)$,
\begin{equation}
    Q_f(x,p)\geq \frac{\lambda(c)m_K}{c-p}>M_K\geq Q_f(x,0).
\end{equation}
Hence for $x\in[0,K]$, the infimum of $Q_f(x,\cdot)$ over $[0,c)$ is attained, every minimizer lies in $[0,c-\eta_K]$, and $\inf_{p\in[0,c)}Q_f(x,p)=\min_{p\in[0,c-\eta_K]}Q_f(x,p)$. Since $Q_f$ is continuous on the compact set $[0,K]\times[0,c-\eta_K]$, this minimum depends continuously on $x\in[0,K]$ and it is bounded from below by $\lambda(c)m_K/c>0$. In particular, if $f$ is as in the first step, then $f'$ coincides a.e. with the continuous function $x\mapsto \inf_{p\in[0,c)}Q_f(x,p)$. As $f$ is locally absolutely continuous, $f\in C^1([0,\infty))$ and \eqref{HJBnew} holds for every $x\geq 0$.
\\
\\
Now we show the uniqueness of the solution to \eqref{HJBnew}. Therefore we let $f_1,f_2\in C^1([0,\infty))$ satisfy \eqref{HJBnew} for all $x\geq 0$ with $f_1(0)=f_2(0)=a$ and fix $K>0$. By our previous considerations, there exists some $\eta\in(0,c)$, such that for $x\in[0,K]$ and $i=1,2$, the infimum of $Q_{f_i}(x,\cdot)$ is attained at some $p_i(x)\in[0,c-\eta]$. Since $p_1(x)$ minimizes $Q_{f_1}(x,\cdot)$, we can use \eqref{A_f(x,p)} for $f_1$ and $f_2$ and get
\begin{align}
    f_1'(x)-f_2'(x)&\leq Q_{f_1}(x,p_2(x))-Q_{f_2}(x,p_2(x))\\
    &= \frac{\lambda(p_2(x))}{c-p_2(x)}\int_{0}^x \left(1-G\left(\frac{x-z}{r(p_2(x))}\right)\right)(f_1'(z)-f_2'(z))dz\\
    &\leq \frac{\lambda_0}{\eta}\int_{0}^x\vert f_1'(z)-f_2'(z) \vert dz.
\end{align}
By interchanging the roles of $f_1$ and $f_2$ and using $p_1(x)$ instead of $p_2(x)$, we obtain the same bound for $f'_2(x)-f'_1(x)$. Hence $u(x):=\int_{0}^x \vert f_1'(z)-f_2'(z) \vert dz$ satisfies $u'\leq (\lambda_0/\eta)u$ on $[0,K]$ and $u(0)=0$, which leads to $u\equiv 0$ on $[0,K]$ by Gronwall's inequality. Thus $f_1=f_2$ on $[0,K]$ and as $K$ was arbitrary, we obtain $f_1=f_2$, which shows the uniqueness.
\\
\\
The last step is to show the existence of a $C^1([0,\infty))$ solution to \eqref{HJBnew}. We denote by $\mathcal{C}_a$ the set of locally absolutely continuous functions $f:[0,\infty)\to \mathbb{R}$ with $f(0)=a$, whose derivative satisfies $f'\geq 0$ and is bounded on compact sets. For $f\in\mathcal{C}_a$, we get by \eqref{A_f(x,p)} that $A_f\geq 0$ and $A_f(x,0)\leq f(x)$. Hence we obtain
\begin{equation}
    0\leq \inf_{p\in[0,c)}Q_f(x,p)\leq Q_f(x,0)\leq \lambda_0f(x)/c.
\end{equation}
Moreover, $x\mapsto \inf_{p\in[0,c)} Q_f(x,p)$ is measurable by the fact that we can intersect the interval $[0,c)$ with $\mathbb{Q}$ without changing the infimum. We define
\begin{equation}\label{operatorV}
    (\mathcal{V}f)(x):=a+\int_{0}^x \inf_{p\in[0,c)}Q_f(z,p)dz, \quad x\geq 0,
\end{equation}
where $(\mathcal{V}f)'$ always denotes the integrand in \eqref{operatorV}. Clearly $\mathcal{V}$ maps $\mathcal{C}_a$ into itself and $f$ is a fixed point of $\mathcal{V}$ if and only if the HJB equation \eqref{HJBnew} holds for almost every $x\geq 0$.
\\
By \eqref{A_f(x,p)}, $A_f(x,p)$ is non-decreasing in $f'$. If $f,h\in\mathcal{C}_a$ with
$f'\leq h'$, then $A_f\le A_h$, hence $Q_f\le Q_h$ and $(\mathcal Vf)'\le(\mathcal Vh)'$.
\\
Let $\delta^0$ denote the survival probability under $p\equiv 0$. By the net-profit condition, $\delta^0(0)=1-\lambda_0\mathbb{E}[X]/c>0$ and $\delta^0$ is a non-decreasing $C^1$-solution of the classical integro-differential equation (see Section 5.3 in \citet{schmidli2017risk}). Hence $f_0:=\frac{a}{\delta^0(0)}\delta^0$ satisfies $f_0(0)=a$ and $f_0'(x)=Q_{f_0}(x,0)\in[0,\lambda_0f_0(x)/c]$, so $f_0\in\mathcal{C}_a$. We define the sequence $f_n:=\mathcal{V}f_{n-1}$ for $n\geq 1$. Then $f_1'=\inf_{p}Q_{f_0}(\cdot,p)\leq Q_{f_0}(\cdot,0)=f_0'$ and if $f_n'\leq f_{n-1}'$, the monotonicity of $\mathcal{V}$ yields $f_{n+1}'\leq f_n'$. Consequently $0\leq f_{n+1}'\leq f_n'\leq f_0'$ for all $n$ and hence the limit $\ell(x):=\lim_{n\to\infty}f_n'(x)$ exists and $0\leq \ell\leq f_0'$. If we set $f(x):=a+\int_{0}^x \ell(z)dz$, then $f\in\mathcal{C}_a$. By \eqref{A_f(x,p)} and dominated convergence, $A_{f_n}(x,p)\downarrow A_f(x,p)$ and hence $Q_{f_n}(x,p)\downarrow Q_f(x,p)$ for all $x\geq 0$ and $p\in[0,c)$. Moreover by interchanging infima,
\begin{equation}
    \ell(x)=\inf_n f'_{n+1}(x)=\inf_n\inf_{p\in[0,c)}Q_{f_n}(x,p)=\inf_{p\in[0,c)}\inf_n Q_{f_n}(x,p)=\inf_{p\in[0,c)}Q_f(x,p),
\end{equation}
that is, $f=\mathcal{V}f$. By the first two steps, $f\in C^1([0,\infty))$ is strictly increasing and satisfies \eqref{HJBnew} for every $x\geq 0$. Finally, $0\leq \ell\leq f_0'$ and $\delta^0\leq 1$ give $a\leq f\leq f_0\leq a/\delta^0(0)$, so $f$ is bounded and $\lim_{x\to\infty}f(x)\in(a,\infty)$. Hence the statement follows.

\end{proof}
\noindent
The previous lemma establishes the existence of a solution to the HJB equation with the desired conditions. 
\subsection{Verification Theorem}
We now return to the optimization problem. First, we choose a measurable version of the minimizer in \eqref{HJBnew} which we denote by $p^*$. For each $n\in\mathbb{N}$, by Lemma \ref{lemma2.3}, the minimization in \eqref{HJBnew} for $x\in[0,n]$ can be restricted to the compact set $[0,c-\eta_n]$. Since $Q_f$ from the proof of Lemma \ref{lemma2.3} is continuous in $(x,p)$, by Theorem 18.19 in \citet{RePEc:spr:sprbok:978-3-540-29587-7} we obtain the existence of a Borel-measurable minimizing selector $p_n$ on $[0,n]$. Defining $p^*(x)=p_n(x)$ for $x\in[n-1,n)$ gives a Borel-measurable minimizing feedback map $p^*:[0,\infty)\to[0,c)$. By Lemma \ref{lemma2.3}, $p^*(x)\leq c-\eta_K$ for all $x\in[0,K]$ and $K>0$. We extend $p^*(x):=0$ for any $x<0$. 
\\
Between two claims, the surplus under $p^*$ solves $y'=c-p^*(y)$. Since $p^*$ is
only measurable, we use that $c-p^*(z)\ge\eta_K>0$ for $z\in[0,K]$ and every
$K>0$. The function $\Phi(z):=\int_0^z(c-p^*(v))^{-1}dv$ is then finite,
continuous and strictly increasing with $\Phi(z)\ge z/c$, and
$y(t)=\Phi^{-1}(\Phi(y(0))+t)$ is the unique solution. Hence $R^{p^*}$ is well
defined, the strategy $(p^*(R^{p^*}_{t-}))_{t\ge0}$ is predictable, and $R^{p^*}$
is a piecewise deterministic Markov process (PDMP).
\\
As described before we will now take a solution to the HJB equation and normalize it such that the function tends to $1$ as $x$ tends to $\infty$. We need this property since, if the insurer's capital tends towards $\infty$, the probability of survival should tend towards $1$. The following theorem verifies this solution.
\begin{theorem}\label{Verification}
    Let $f$ be the unique solution to \eqref{HJBnew} with $f(0)=a$, then $\delta(x)=f(x)/\lim_{y\to\infty}f(y)$ for all $x\geq 0$. In particular $\delta\in C^1([0,\infty))$. Moreover, the strategy $p^*(R^{p^{*}}_{t-})$ is optimal, where $p^*(x)$ is a measurable minimizer of the right-hand side of \eqref{HJBnew}.
\end{theorem}
\begin{proof}
Let $f$ be the solution constructed in the previous lemma with $f(0)=a>0$ and let $p=(p_s)_{s\geq 0}\in\mathcal{A}$ be arbitrary. Moreover, let $\tau^p:=\inf\{t\geq 0: R_t^{p}< 0\}$.
Between two consecutive retained claim times $\tilde{T}_k$ and $\tilde{T}_{k+1}$, we know that $dR_s^p=(c-p_s)ds$. Hence we can write with $f=0$ on $(-\infty,0)$,
\begin{equation}\label{fbeschreibung}
    f(R_{t\wedge\tau^p}^p)=f(x)+\int_{0}^{t\wedge\tau^p}(c-p_s)f'(R_s^p)ds+\int_{0}^{t\wedge\tau^p}\int_{0}^{\infty} [f(R_{s-}^p-r(p_s)y)-f(R_{s-}^p)]\mu^p(ds,dy),
\end{equation}
where 
\begin{equation*}
    \mu^p(ds,dy):=\int_{0}^{1}\mathds{1}_{\left\{{z\leq\frac{\lambda(p_s)}{\lambda_0}}\right\}}\mu(ds,dy,dz),
\end{equation*}
for the Poisson random measure $\mu$. Moreover, let $\tilde{\mu}^p:=\mu^p-\nu^p$, where $\nu^p$ is the predictable compensator of $\mu^p$, which is given by
\begin{equation*}
    \nu^p(ds,dy)=\lambda(p_s)dG(y)ds.
\end{equation*}
Then we can rewrite \eqref{fbeschreibung} as
\begin{align*}
    f(R_{t\wedge\tau^p}^p)=&f(x)+\int_{0}^{t\wedge\tau^p}(c-p_s)f'(R_s^p)ds+\int_{0}^{t\wedge\tau^p}\int_{0}^{\infty}[f(R_{s-}^p-r(p_s)y)-f(R_{s-}^p)]\tilde{\mu}^p(ds,dy)\\&+\int_{0}^{t\wedge\tau^p}\lambda(p_s)\int_{0}^{\infty}[f(R_{s-}^p-r(p_s)y)-f(R_{s-}^p)]dG(y)ds.
\end{align*}
If we combine the integrals, we get
\begin{align}\label{fR_ttaup^p}
    f(R_{t\wedge\tau^p}^p)=&f(x)+\int_{0}^{t\wedge\tau^p}\left[(c-p_s)f'(R_s^p)+\lambda(p_s)\int_{0}^{\infty}[f(R_s^p-r(p_s)y)-f(R_s^p)]dG(y)\right]ds\\&+\int_{0}^{t\wedge\tau^p}\int_{0}^{\infty}[f(R_{s-}^p-r(p_s)y)-f(R_{s-}^p)]\tilde{\mu}^p(ds,dy).\nonumber
\end{align}
For simplicity we use the following notation.
For $z\geq 0$ and $q\in[0,c],$
\begin{equation*}
    \mathcal{L}^qf(z):=(c-q)f'(z)+\lambda(q)\int_{0}^\infty \left[ f(z-r(q)y)-f(z) \right]dG(y)=(c-q)f'(z)-\lambda(q)A_f(z,q)
\end{equation*}
and
\begin{equation*}
    \tilde{M}_t^p:=\int_{0}^{t\wedge\tau^p}\int_{0}^\infty \left[f(R_{s-}^p - r(p_s)y)-f(R_{s-}^p)\right]\tilde{\mu}^p(ds,dy).
\end{equation*}
Then we can write with \eqref{fR_ttaup^p}
\begin{equation*}
    f(R_{t\wedge\tau^p}^p)=f(x)+\int_{0}^{t\wedge\tau^p}\mathcal{L}^{p_s}f(R_s^p)ds+\tilde{M}_t^p.
\end{equation*}
Since $f$ is bounded, the integrand in $\tilde{M}^p$ is bounded and predictable. By Theorem 3.1 in \citet{ikeda2014stochastic}, $\tilde{M}^p$ is a martingale with $\tilde{M}_0^p=0$. 
Since $f$ is strictly increasing with $f(0)=a>0$, \eqref{A_f1} gives $A_f(z,q)>0$ for all $z\geq 0$ and $q\in[0,c]$. Together with \eqref{HJBnew}, we obtain
\begin{equation}\label{generatornonpos}
    \mathcal{L}^qf(z)\leq 0\quad \text{for all } z\geq 0, q\in[0,c],
\end{equation}
with equality if $q=p^*(z)$.
\\
Let $p$ be an arbitrary strategy. By the fact that $f=0$ on $(-\infty,0)$
\begin{align*}
        f(x)&=\mathbb{E}[f(R^p_{\tau^p\wedge t})]\\&-\mathbb{E}\left[\int_{0}^{t\wedge\tau^p}\left\{(c-p_s)f'(R^p_s)+\lambda(p_s)\left(\int_{0}^{R_s^p/r(p_s)}f(R^p_s-r(p_s)y)dG(y)-f(R^p_s)\right)\right\}ds\right].
    \end{align*}
    By \eqref{generatornonpos}, the second expectation in the previous is non-positive. Therefore we obtain
    \begin{equation*}
        f(x)\geq \mathbb{E}[f(R^p_{\tau^p\wedge t})]
    \end{equation*}
    Letting $t \to \infty$ and using Remark \ref{remarkruin} gives 
    \begin{equation*}
        f(x)\geq \lim_{y\to\infty}f(y)\mathbb{P}[\tau^p=\infty|R_0^p=x]
    \end{equation*}
    and, taking the supremum over $p\in\mathcal{A}$, $f(x)/\lim_{y\to\infty}f(y)\geq\delta(x)$. Performing the same steps with the strategy $p^*(R_{t-}^{p^*})$ yields 
    \begin{equation*}
    f(x)=\mathbb{E}[f(R^{p^*}_{\tau\wedge t})]
    \end{equation*}
    and letting again $t\to \infty$ gives 
    \begin{equation*}
    f(x)=\lim_{y\to\infty}f(y)\mathbb{P}[\tau=\infty|R_{0}^{p^*}=x]
    \end{equation*}
    which leads to $f(x)/\lim_{y\to\infty}f(y)=\delta(x)$ and proves the statement.
\end{proof}
\noindent
This establishes the characterization of the value function and an optimal feedback control. In fact, we were able to show that the value function solves the associated HJB equation to the control problem and that the optimal strategy is of feedback type. In particular $\psi=1-\delta$ solves \eqref{HJBruin} and the heuristic derivation in Section 2.2 is justified a posteriori. In the following section, we will consider some initial applications and special cases.
\section{Exclusive Control of Intensity}
\noindent
We next consider a special case of the presented model in \eqref{surplus}. In this case, we assume that prevention only affects the claim intensity but not claim severity. That is, $r\equiv1$.
\\
\\
The controlled surplus is then given by 
\begin{equation*}
    R_t^p=x+\int_{0}^t(c-p_s)ds-\sum_{j=1}^{N_t}I_j^pX_j,
\end{equation*}
with the definitions as before (cf. \eqref{surplus}). This model is a stochastic control version of the model presented in \citet{gauchon2020optimal}. We will show below that the result of \citet{gauchon2020optimal} for the optimal prevention level extends to our model in the sense that the optimal control will be constant and equal to the optimal prevention level from the static model (\citet{gauchon2020optimal}).
We prove this in the following theorem. Using the results from the previous section, the proof will be simpler, since we have already shown that the optimal feedback map is given by a pointwise minimizer of the right-hand side of \eqref{HJBnew}.

\begin{theorem}\label{loiselequivalenttheorem}
    Suppose that $r\equiv1$ and $\lambda:[0,c]\to (0,\lambda_0]$ is $C^2([0,c])$, where we take one sided derivatives at $p=0$ and $p=c$, non-increasing and strictly convex with $\lambda(0)=\lambda_0$. Then there exists a unique optimal prevention level $p^*\in[0,c)$ and the optimal feedback strategy is constant, that is, 
    \begin{equation*}
    p^*(x)=p^*, \text{ for all } x\geq 0.
    \end{equation*}
    $p^*$ is strictly positive if and only if
    \begin{equation}\label{pgrößer0bedingung}
        c+\frac{\lambda(0)}{\lambda'(0)}> 0.
    \end{equation}
    In this case $p^*$ is given by the unique solution to the equation
    \begin{equation*}
        p^*=c+\frac{\lambda(p^*)}{\lambda'(p^*)}.
    \end{equation*}
    \end{theorem}
    \begin{proof}
        By Theorem \ref{Verification}, an optimal feedback control is obtained by pointwise minimization of the right-hand side of \eqref{HJBnew}. Since 
        \begin{equation*}
            \delta(x)-\int_{0}^x\delta(x-y)dG(y)
        \end{equation*}
        is positive and independent of $p$, the pointwise minimizer in \eqref{HJBnew} for $p<c$ is given by the minimizer of
        \begin{equation*}
            \frac{\lambda(p)}{c-p}.
        \end{equation*}
        This proves that $p^*(x)\equiv p^*$ is constant if it exists. As already discussed, the case where $p = c$ cannot be optimal, by the fact that in this case the probability of ruin is $1$. We shall therefore consider only $p \in[0, c)$ in what follows.
    For $p\in [0,c)$, define $h(p):=\frac{\lambda(p)}{c-p}$. $h$ is continuous on $[0,c)$ and satisfies
    \begin{equation*}
        \lim_{p\uparrow c}h(p)=\infty.
    \end{equation*}
    Hence $h$ attains its minimum in $[0,c)$. Since $\lambda$ is non-increasing and strictly convex, $\lambda'$ is strictly increasing with $\lambda'\leq 0$. Hence $\lambda'(p)<\lambda'(c)\leq 0$ for any $p\in[0,c)$.
    Observe that
    \begin{equation*}
        h'(p)=0 \text{ if and only if } p=c+\frac{\lambda(p)}{\lambda'(p)}.
    \end{equation*}
    To show that $p^*$ is unique, we define $g(p)=c+\frac{\lambda(p)}{\lambda'(p)}-p$ for $p\in[0,c)$. Indeed we have 
\begin{equation}\label{gpgegenc}
    \lim_{p\to c}g(p)<0.
\end{equation}
    Moreover,
    \begin{equation*}
        g'(p)=-\frac{\lambda(p)\lambda''(p)}{\lambda'(p)^2}
    \end{equation*}
    is non-positive by strict convexity of $\lambda$ and it cannot be $0$ on a whole interval. Hence $g$ is strictly decreasing. By continuity of $g$ and \eqref{gpgegenc} it has exactly one zero in $[0,c)$ if and only if
    \begin{equation*}
        g(0)=c+\frac{\lambda(0)}{\lambda'(0)}\geq 0.
    \end{equation*}
    Since 
    \begin{equation*}
        h'(p)=\frac{\lambda'(p)g(p)}{(c-p)^2}
    \end{equation*}
    and $\lambda'(p)<0$, the sign of $h'$ is opposite to that of $g$. If $g(0)>0$, then $h$ is strictly decreasing before the unique zero of $g$ and strictly increasing afterwards. This zero is therefore the unique minimizer $p^*$. If $g(0)\leq 0$ then $h$ is strictly increasing on $[0,c)$ and its unique minimizer is $p^*=0$.
    This proves the claimed assertion.
    \end{proof}
    \noindent
    In particular, the optimal prevention level $p^*$ does not depend on the surplus level $x$. It coincides with the optimal constant prevention level for ruin minimization obtained by \citet{gauchon2020optimal}. Under this constant strategy, the surplus process is a classical Cramér-Lundberg process with premium rate $c-p^*$, claim intensity $\lambda(p^*)$, and claim size distribution $G$.
\begin{figure}[H]
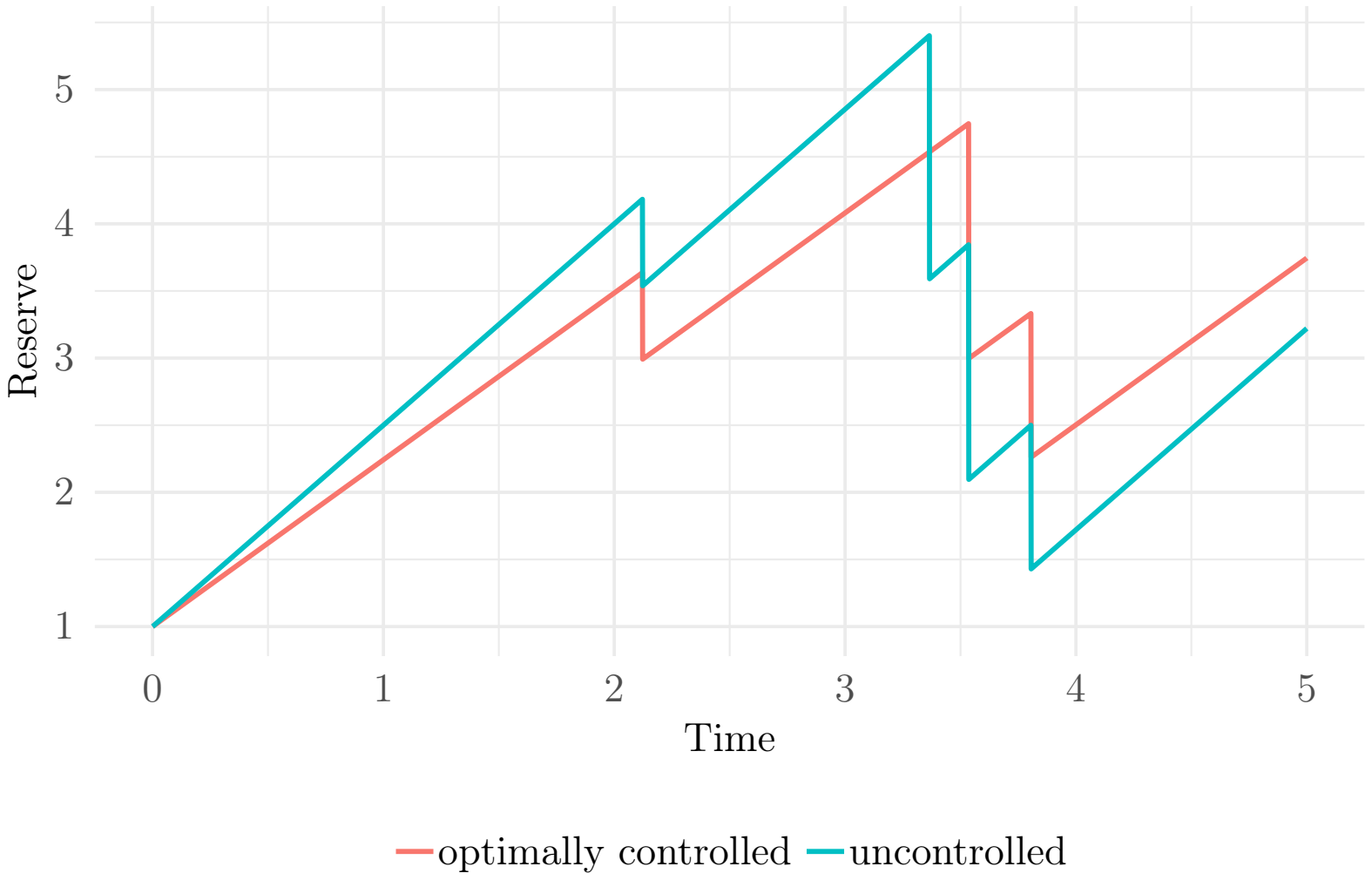


\caption{One realization of $(R_t^p)_t$ under $p=0$ and $p=p^*$}
\label{paths}
\end{figure}
\noindent
Figure \ref{paths} compares sample paths of the uncontrolled and optimally controlled surplus processes $R^p$ for $t\in[0,5]$ in the case where $r\equiv 1$. One path is uncontrolled, that is, $p$ is constantly $0$. The other results from applying the optimal strategy to the same realization from $R$. We set the initial capital $x=1$, $\lambda_0=1$, $c=1.5$, $r\equiv 1$, $\lambda(p)=1/(p+1)$ and $X_1\sim \text{Exp}(1)$. By Theorem \ref{loiselequivalenttheorem}, the optimal prevention strategy $p^*$ is constant with value $1/4$. Therefore the slope of the red curve between two claims is $5/4$. On the other hand, some of the original claims are prevented. This can also be seen in the figure. The sizes of retained claims remain unchanged, since $r\equiv 1$ in our example.
\\
We will discuss further numerical examples in Section 5 of this paper.
\section{Asymptotics of the Optimal Feedback Strategy}
\noindent
In this section, we examine the asymptotic behavior of the optimal feedback map $p^*(x)$ in the general case (see \eqref{surplus}). We consider the case where $G$ is light-tailed and the adjustment coefficient exists for any prevention level $p$ that satisfies the net-profit condition.
We first define the adjustment function $\Theta$ as a function of $y\geq0$ and constant prevention effort $p\in[0,c]$. Since under a constant prevention effort $p\in[0,c)$, our model reduces to a classical Cramér-Lundberg process with premium rate $c-p$, intensity $\lambda(p)$ and claim sizes $r(p)X_i$, for any $i\in\N$, we can find the adjustment function as 
\begin{equation*}
    \Theta(y,p):=\lambda(p)[M_X(r(p)y)-1]-(c-p)y,
\end{equation*}
where $M_X$ denotes the moment generating function of the original claim size $X$. Let $\mathcal{P}:=\{p\in[0,c):\lambda(p)\mathbb{E}[r(p)X_1]<c-p\}$ be the set of prevention levels that satisfy the net-profit condition. Since $\lambda r$ is convex, the function $\Phi(p):= c-p-\lambda(p)r(p)\mathbb{E}[X]$ is concave with $\Phi(0)>0>\Phi(c)$. Hence $\mathcal{P}=[0,\bar{p})$ for some $\bar{p}\in(0,c)$.
For any $p\in\mathcal{P}$, the equation
\begin{equation*}
    \Theta(y,p)=0
\end{equation*}
has the trivial solution $y=0$. By assumption, there exists another solution $y>0$ to the equation. This non-trivial solution is also called the adjustment coefficient. The adjustment coefficient depends on the choice of $p$, therefore we write $Y(p)$ for the adjustment coefficient under prevention effort $p$. We define 
\begin{equation*}
    Y:=\sup_{p\in\mathcal{P}}Y(p),
\end{equation*}
the maximal adjustment coefficient. The fact that this supremum will be attained under very mild conditions will be shown in Lemma \ref{Watersversionlemma}. 
\\
\\
Since all the parts in $\Theta$ are continuous in $p\in\mathcal{P}$, it also holds, for any fixed $y$, such that $M_X(y)$ exists that the mapping $p\mapsto\Theta(y,p)$ is continuous. By standard properties of the adjustment function (see for instance \citet{schmidli2017risk}), for any fixed $p\in\mathcal{P}$, $\Theta(\cdot,p)$ is strictly convex. As discussed above, $\Theta(0,p)=0$ and by definition $\Theta(Y(p), p)=0$. Therefore $\Theta(Y,p)\geq 0$ for all $p\in\mathcal{P}$, such that it is well-defined. For $p\in[0,c]\setminus\mathcal{P}$, the function $\Theta(\cdot,p)$ is strictly convex as well, with $\Theta(0,p)=0$ and $\partial_y\Theta(0,p)=\lambda(p)r(p)\mathbb{E}[X]-(c-p)\geq 0$, hence $\Theta(y,p)>0$ for all $y> 0$. Consequently $\Theta(Y,p)\geq 0$ for all $p\in[0,c]$, with equality if and only if $p\in\mathcal{P}$ and $Y(p)=Y$. If $0<y<Y$, then by definition of $Y$, there is a $p\in\mathcal{P}$, such that $\Theta(y,p)<0$. Therefore equivalently, we can define $Y$ via the solution to
\begin{equation*}
    \inf_{p\in\mathcal{P}}\Theta(y,p)=0.
\end{equation*}
\\
\\
The following lemma is an extension of a result of \citet{WATERS198317} to the case of prevention. The lemma will be helpful to characterize the asymptotics of the feedback map at the end of this section. For this section we refer to Section 4.2 in \citet{schmidli2007stochastic}, as the method used to characterize the asymptotic behavior of the optimal prevention control is similar to the method used in the reinsurance case.  
\begin{lemma}\label{Watersversionlemma}
    Suppose that $\lambda$ and $r$ are positive, twice continuously differentiable, non-increasing with $\lambda(0)=\lambda_0$ and $r(0)=1$ and convex. Moreover, suppose that $M(y,p):=M_X(r(p)y)$ is twice differentiable in $y$ and $p$. Assume that for every $p\in\mathcal{P}$ at least one of the following properties holds,
   \begin{enumerate}\label{properties}
        \item $\lambda''(p)>0$, \item $\lambda'(p)r'(p)+\lambda(p)r''(p)>0$ \item $r'(p)<0$,
    \end{enumerate}
    then the function $p\mapsto Y(p)$ has a unique maximum in $\mathcal{P}$.
\end{lemma}
\begin{proof}
    In what follows, we denote by $M_y$ the partial derivative of $M$ with respect to the first coordinate, and by $M_p$ the partial derivative of $M$ with respect to the second coordinate.
    By the previous definitions of this section we have that 
    \begin{equation*}
        \Theta(y,p):= \lambda(p)[M(y,p)-1]-(c-p)y
    \end{equation*}
    and
    \begin{equation}\label{thetaequation}
    \Theta(Y(p),p)=0.
    \end{equation}
    By the implicit function theorem we differentiate $\Theta(Y(p),p)$ with respect to $p$,
    \begin{align} \label{thetaableitung} & \frac{d}{dp}\Theta(Y(p),p)=\Theta_y(Y(p),p)Y'(p)+\Theta_p(Y(p),p)\\&=\left[\lambda(p)M_{y}(Y(p),p)-(c-p)\right]Y'(p)+\lambda'(p)M(Y(p),p)+\lambda(p)M_{p}(Y(p),p)-\lambda'(p)+Y(p).\nonumber
    \end{align}
    Since \eqref{thetaequation} holds for any $p\in\mathcal{P}$, we get that the derivative in \eqref{thetaableitung} is equal to $0$. Therefore we find an expression for $Y'$,
    \begin{equation}\label{Ystrichausdruck}
        Y'(p)=\frac{\lambda'(p)[1-M(Y(p),p)]-\lambda(p)M_{p}(Y(p),p)-Y(p)}{\lambda(p)M_{y}(Y(p),p)-(c-p)}.
    \end{equation}
    Suppose that there exists a $\hat{p}\in\mathcal{P}$ with $Y'(\hat{p})=0$, then by \eqref{Ystrichausdruck}, 
    \begin{equation*}
        \lambda'(\hat{p})[1-M(Y(\hat{p}),\hat{p})]-\lambda(\hat{p})M_{p}(Y(\hat{p}),\hat{p})-Y(\hat{p})=0.
    \end{equation*}
    We treat the numerator and the denominator of the derivative of $Y$ separately. Define
    \begin{equation*}
        u(p):=\lambda'(p)[1-M(Y(p),p)]-\lambda(p)M_{p}(Y(p),p)-Y(p)
    \end{equation*}
    and
    \begin{equation*}
        v(p):=\lambda(p)M_{y}(Y(p),p)-(c-p).
    \end{equation*}
    Moreover we can evaluate the derivatives $u'$ and $v'$ at $\hat{p}$. Then we get
    \begin{equation*}
        u'(\hat{p})=\lambda''(\hat{p})[1-M(Y(\hat{p}),\hat{p})]-2\lambda'(\hat{p})M_{p}(Y(\hat{p}),\hat{p})-\lambda(\hat{p})M_{pp}(Y(\hat{p}),\hat{p})
    \end{equation*}
    and
    \begin{equation*}
        v'(\hat{p})=\lambda'(\hat{p})M_{y}(Y(\hat{p}),\hat{p})+\lambda(\hat{p})M_{yp}(Y(\hat{p}),\hat{p})+1.
    \end{equation*}
    We want to show that for any $\hat{p}$ with $Y'(\hat{p})=0$, $Y$ has a local maximum at $\hat{p}$. We consider the second derivative of $Y$ at $\hat{p}$
    \begin{equation*}
        Y''(\hat{p})=\frac{\lambda''(\hat{p})[1-M(Y(\hat{p}),\hat{p})]-2\lambda'(\hat{p})M_{p}(Y(\hat{p}),\hat{p})-\lambda(\hat{p})M_{pp}(Y(\hat{p}),\hat{p})}{\lambda(\hat{p})M_{y}(Y(\hat{p}),\hat{p})-(c-\hat{p})}.
    \end{equation*}
    By the convexity of $\Theta(\cdot,\hat{p})$, the denominator is strictly positive. Therefore to ensure that $Y$ has a local maximum at $\hat{p}$, we have to show that 
    \begin{equation*}
        \lambda''(\hat{p})[1-M(Y(\hat{p}),\hat{p})]-2\lambda'(\hat{p})M_{p}(Y(\hat{p}),\hat{p})-\lambda(\hat{p})M_{pp}(Y(\hat{p}),\hat{p})< 0.
    \end{equation*}
    By interchanging derivative and expectation, this condition is equivalent to
    \begin{align*}
        &\lambda''(\hat{p})\left[1-\mathbb{E}\left[e^{r(\hat{p})Y(\hat{p})X_1}\right]\right]-2\lambda'(\hat{p})r'(\hat{p})Y(\hat{p})\mathbb{E}\left[X_1e^{r(\hat{p})Y(\hat{p})X_1}\right]\\&-\lambda(\hat{p})\mathbb{E}\left[Y(\hat{p})X_1e^{r(\hat{p})Y(\hat{p})X_1}\left(r''(\hat{p})+r'(\hat{p})^2Y(\hat{p})X_1\right)\right]<0.
    \end{align*}
    From the basic properties of $\lambda$ and $r$, the left-hand side of the latter inequality is non-positive. Moreover it is negative if at least one of the three properties from the lemma holds.
    This proves that under the assumptions of the lemma, any point $\hat{p}$ with $Y'(\hat{p})=0$ is a local maximum. The uniqueness follows by contradiction. Suppose there are $p_1<p_2$ such that both are local maxima, then there exists a $q\in[p_1,p_2]$ where $Y$ is minimal. Since $p_1$ and $p_2$ are local maxima, $q\neq p_1,p_2$. Therefore $q\in(p_1,p_2)$, but then $Y'(q)=0$, which is a contradiction, since from the above we know that every critical point is a local maximum. We conclude that $\hat{p}$ is the unique maximum. If there exists no $\hat{p}$ such that $Y'(\hat{p})=0$, then $Y$ is necessarily decreasing and the unique maximum is attained at $\hat{p}=0$. This comes from the fact that for any $p\in\mathcal{P}$ we have 
    \begin{equation}\label{pbargleichung}
        0<Y(p)\leq \frac{2(c-p-\lambda(p)r(p)\mathbb{E}[X])}{\lambda(p)r(p)^2\mathbb{E}[X^2]},
    \end{equation}
    by the definition of $\Theta$ and $e^u\geq 1+u+u^2/2$. Letting $p\to\bar{p}$ in \eqref{pbargleichung} gives
    \begin{equation*}
        \lim_{p\to\bar{p}}Y(p)=0.
    \end{equation*}
    This proves the statement.
\end{proof}
\noindent
As discussed in the proof of the previous lemma, if the marginal effect of prevention investment is too small, the prevention level that maximizes the adjustment coefficient is $\hat{p}=0$.
The following corollary provides conditions on the functions $\lambda$ and $r$ under which $\hat{p}=0$.
\begin{corollary}
    Under the assumptions of Lemma \ref{Watersversionlemma}, it holds that $\hat{p}=0$ if and only if
    \begin{equation*}
        \lambda'(0)\geq \frac{Y(0)\left(1+\lambda_0r'(0)\mathbb{E}\left[X_1e^{Y(0)X_1}\right]\right)}{1-\mathbb{E}\left[e^{Y(0)X_1}\right]}.
    \end{equation*}
\end{corollary}
\begin{proof}
    This follows immediately by deriving from \eqref{Ystrichausdruck} the condition for which
    \begin{equation*}
        Y'(0)\leq 0.
    \end{equation*}
\end{proof}
\begin{remark}
    Our previous result is consistent with the results from Theorem \ref{loiselequivalenttheorem}, as well as the results from Proposition 1 in \citet{gauchon2020optimal}. If we set $r\equiv 1$, the condition from the previous corollary simplifies to 
    \begin{equation*}
        \lambda'(0)\geq \frac{Y(0)}{1-\mathbb{E}[e^{Y(0)X_1}]}.
    \end{equation*}
    By the adjustment equation for $p=0$, the right-hand side is $-\frac{\lambda_0}{c}$. Rearranging terms we get that $\hat{p}=0$ if and only if
    \begin{equation*}
        c+\frac{\lambda_0}{\lambda'(0)}\leq 0,
    \end{equation*}
    which is consistent with the result from \eqref{pgrößer0bedingung} and \citet{gauchon2020optimal}.
\end{remark}
\noindent
As before, define
\begin{equation*}
\psi(x):=1-\delta(x)
\end{equation*}
for the ruin probability under the optimal control $p^*$. By the considerations above and the Lundberg inequality (see for instance \citet{asmussenalbrecher}), we immediately obtain that 
\begin{equation}\label{AbschätzungoptimaleRW}
    \psi(x)\leq \psi^{\hat{p}}(x)\leq e^{-Yx},
\end{equation}
where $\hat{p}:=\text{arg}\max_{p\in\mathcal{P}}Y(p)$, since the constant strategy $\hat{p}\in\mathcal{A}$. Throughout the remainder of this section we additionally assume that $M_X(Y)<\infty$.
\\
\\
We define the following process $L$,
\begin{equation*}
    L_t:=\exp\left\{-Y(R_t^{p^*}-x)-\int_{0}^t\Theta(Y,p^*(R_s^{p^*}))ds\right\},
\end{equation*}
for $t\geq 0$, where $p^*$ is the optimal feedback strategy. Moreover we set $p^*(x)=0$, for $x<0$ as before. Expanding the definition yields
\begin{equation}\label{Martingaldefinition}
    L_t=\exp\left\{\sum_{j=1}^{N_t}I_j^{p^*}r(p^*(R^{p^{*}}_{T_{j}-}))YX_j-\int_{0}^t\lambda(p^*(R_s^{p^*}))\left[M_X(Yr(p^*(R_s^{p^*})))-1\right]ds\right\}.
\end{equation}
The following lemma shows that $L$ is a martingale with mean $1$. This will be needed to change the measure $\mathbb{P}$ via $L$ to a new measure $\mathbb{P}^*$ and get an expression for the ruin probability in terms of $\mathbb{P}^*$.
\\
We recall the notation $\tilde{T}_j$, for the $j$-th claim, which is retained by the indicator, with the convention $\tilde{T}_0=0$.
\begin{lemma}\label{Lemmamartingale}
    $L$ is a strictly positive martingale with $\mathbb{E}[L_t]=1$ for all $t\geq 0$.
\end{lemma}
\begin{proof}
The proof borrows arguments from Lemma 4.7 in \citet{schmidli2007stochastic}.
    Strict positivity of $L$ follows immediately from \eqref{Martingaldefinition}. We want to show that $(L_{\tilde{T}_n\wedge t})_{n\geq0}$ is a martingale. By the strong Markov property 
    it is sufficient to show that $\mathbb{E}[L_{\tilde{T}_n\wedge t}]=1$ (see Remark 1.8 in \citet{asmussenalbrecher}). We will prove this identity by induction. For $n=0$ it follows immediately that $\mathbb{E}[L_{\tilde{T}_0\wedge t}]=\mathbb{E}[L_0]=1$. Suppose now that $\mathbb{E}[L_{\tilde{T}_{n-1}\wedge t}]=1$. We want to show that $\mathbb{E}[L_{\tilde{T}_n\wedge t}|\mathcal{F}_{\tilde{T}_{n-1}}]=L_{\tilde{T}_{n-1}\wedge t}$, since the claim then follows by the tower property. We distinguish between two different cases, namely $\tilde{T}_{n-1}>t$ and $\tilde{T}_{n-1}\leq t$. If $\tilde{T}_{n-1}>t$,
    \begin{equation*}
        \mathbb{E}[L_{\tilde{T}_n\wedge t}|\mathcal{F}_{\tilde{T}_{n-1}}]=\mathbb{E}[L_t|\mathcal{F}_{\tilde{T}_{n-1}}]=L_t=L_{\tilde{T}_{n-1}\wedge t},
    \end{equation*}
    where the second equality follows, since $L_t$ is $\mathcal{F}_{\tilde{T}_{n-1}}$-measurable in this case.

    In the second case $\tilde{T}_{n-1}\leq t$, let $x_s$ denote the continuation of the surplus from $R_{\tilde{T}_{n-1}}^{p^*}$ in the absence of further retained claims. Thus
    \begin{equation*}
        x_s=R_{\tilde{T}_{n-1}}^{p^*}+\int_{\tilde{T}_{n-1}}^s(c-p^*(x_v))dv.
    \end{equation*}
    Conditional on $\mathcal{F}_{\tilde{T}_{n-1}}$, this continuation and the corresponding controls are deterministic. We split the conditional expectation according to whether the next retained claim occurs before time $t$, hence
    \begin{equation*}    \mathbb{E}\left[\frac{L_{\tilde{T}_n\wedge t}}{L_{\tilde{T}_{n-1}\wedge t}}\Bigg| \mathcal{F}_{\tilde{T}_{n-1}}\right]=S_1+S_2,
    \end{equation*}
    where
    \begin{equation*}
        S_1:=\mathbb{E}\left[\frac{L_{\tilde{T}_n\wedge t}}{L_{\tilde{T}_{n-1}\wedge t}}\mathds{1}_{\{\tilde{T}_n>t\}}\Bigg| \mathcal{F}_{\tilde{T}_{n-1}}\right]
    \end{equation*}
    and
    \begin{equation*}
        S_2:=\mathbb{E}\left[\frac{L_{\tilde{T}_n\wedge t}}{L_{\tilde{T}_{n-1}\wedge t}}\mathds{1}_{\{\tilde{T}_n\leq t\}}\Bigg| \mathcal{F}_{\tilde{T}_{n-1}}\right].
    \end{equation*}
    For $s\geq \tilde{T}_{n-1}$ we have 
    \begin{equation*}
        \mathbb{P}[\tilde{T}_{n}>s\vert \mathcal{F}_{\tilde{T}_{n-1}}]=\exp\left( -\int_{\tilde{T}_{n-1}}^s \lambda(p^*(x_v))dv \right).
    \end{equation*}
    Therefore we get 
    \begin{align*}
        S_1&=\exp\left( -\int_{\tilde{T}_{n-1}}^t\lambda(p^*(x_s))[M_X(Yr(p^*(x_s)))-1]ds \right) \mathbb{P}\left[\tilde{T}_n>t|\mathcal{F}_{\tilde{T}_{n-1}}\right]\\&=\exp\left( -\int_{\tilde{T}_{n-1}}^t\lambda(p^*(x_s))M_X(Yr(p^*(x_s)))ds \right).
    \end{align*}
    For $S_2$ we first observe for $s>\tilde{T}_{n-1}$ that
    \begin{equation*}
        \mathbb{P}\left[\tilde{T}_{n}\in ds,\tilde{X}_n\in dy\vert \mathcal{F}_{\tilde{T}_{n-1}}\right]=\lambda(p^*(x_s))\exp\left(-\int_{\tilde{T}_{n-1}}^s\lambda(p^*(x_v))dv\right)dsdG(y).
    \end{equation*}
    If a claim occurs at time $s$, the control is evaluated at the state $x_s$ just before the claim occurrence. Hence
    \begin{align*}
        S_2=& \int_{\tilde{T}_{n-1}}^t\int_{0}^\infty \exp\left(Yr(p^*(x_s))y-\int_{\tilde{T}_{n-1}}^s\lambda(p^*(x_v))\left[M_X(Yr(p^*(x_v)))-1\right]dv\right)\\&\cdot \lambda(p^*(x_s))\exp\left(-\int_{\tilde{T}_{n-1}}^s\lambda(p^*(x_v))dv\right)dG(y)ds.
    \end{align*}
    Performing the integration with respect to $y$ and rearranging terms, we obtain
    \begin{equation*}
        S_2=\int_{\tilde{T}_{n-1}}^t\lambda(p^*(x_s))M_X(Yr(p^*(x_s)))\exp\left(-\int_{\tilde{T}_{n-1}}^s\lambda(p^*(x_v))M_X(Yr(p^*(x_v)))dv\right)ds.
    \end{equation*}
Combining the two expressions for $S_1$ and $S_2$ yields 
    \begin{align*}
        S_1+S_2=&\exp\left(-\int_{\tilde{T}_{n-1}}^t\lambda(p^*(x_s))M_X(Yr(p^*(x_s)))ds\right)\\&+\int_{\tilde{T}_{n-1}}^t\lambda(p^*(x_s))M_X(Yr(p^*(x_s)))\exp\left(-\int_{\tilde{T}_{n-1}}^s\lambda(p^*(x_v))M_X(Yr(p^*(x_v)))dv\right)ds.
    \end{align*}
    From the last equation we see that $S_1+S_2$ is of the form
    \begin{equation*}
        \exp(-A(t))+\int_{\tilde{T}_{n-1}}^tA'(s)\exp(-A(s))ds,
    \end{equation*}
    where
    \begin{equation*}
    A(t):=\int_{\tilde{T}_{n-1}}^t\lambda(p^*(x_s))M_X(Yr(p^*(x_s)))ds,
    \end{equation*}
    which is given by $\exp(-A(\tilde{T}_{n-1}))=1$ by basic calculation. Therefore we obtain that $S_1+S_2=1,$ which proves that $\mathbb{E}[L_{\tilde{T}_n\wedge t}\vert\mathcal{F}_{\tilde{T}_{n-1}}]=L_{\tilde{T}_{n-1}\wedge t}$.
    \\
    Inductively we get that $\mathbb{E}[L_{\tilde{T}_{n}\wedge t}]=1$. Uniform integrability follows as in \citet{schmidli2007stochastic} with
    \begin{equation*}
        L_{\tilde{T}_n\wedge t}\leq\exp\left(\sum_{j=1}^{N_{\tilde{T}_n\wedge t}}I_j^{p^*}r(p_{{T}_j}^*)YX_j\right)\leq \exp\left(\sum_{j=1}^{N_{t}}YX_j\right),
    \end{equation*}
    which is integrable by the fact that $M_X(Y)<\infty$. By letting $n\to\infty$, we obtain the statement of the lemma.
\end{proof}
    \noindent
    Lemma \ref{Lemmamartingale} allows us to change the initial measure $\mathbb{P}$ to a measure $\mathbb{P}^*$, which is defined by
    \begin{equation*}
        \mathbb{P}^*[A]=\mathbb{E}[L_t\mathds{1}_{A}],
    \end{equation*}
    for any $A\in \mathcal{F}_t$. For $s>t$ and $A\in\mathcal{F}_t$ we have 
    \begin{equation*}
        \mathbb{P}^*[A]=\mathbb{E}[L_t\mathds{1}_{A}]=\mathbb{E}[\mathbb{E}[L_s\vert \mathcal{F}_t]\mathds{1}_{A}]=\mathbb{E}[\mathbb{E}[L_s\mathds{1}_{A}\vert \mathcal{F}_t]]=\mathbb{E}[L_s\mathds{1}_{A}].
    \end{equation*}
    Hence $\mathbb{P}^*$ is time-consistent and since $(\Omega,\mathcal{F})$ is the canonical space of the marked point process, this consistent family extends uniquely to a probability measure on $\mathcal{F}_\infty$, which we denote by $\mathbb{P}^*$ again.
    \\
    As a first step, we want to understand how the controlled surplus process $R^{p^*}$ behaves under the new measure, therefore we calculate the law of $R^{p^*}$ under $\mathbb{P^*}$.
    \begin{lemma}\label{lemmaPsternquant}
        Under the measure $\mathbb{P}^*$, $R^{p^*}$ is a piecewise deterministic Markov process. Between jumps it evolves deterministically at rate
        \begin{equation*}
            c-p^*(x).
        \end{equation*}
        At state $x$, the claim intensity is given by
        \begin{equation*}
        \bar{\lambda}(x)=\lambda(p^*(x))M_X(Yr(p^*(x))).
        \end{equation*}
        Moreover the corresponding 
        unscaled claim size distribution function is given by 
        \begin{equation*}
        \bar{G}_x(y)=\frac{1}{M_X(Yr(p^*(x)))}\int_{0}^y e^{Yr(p^*(x))z}dG(z).
        \end{equation*}
        That is, if $R_{\tilde{T}_{n}-}^{p^*}=x$, then 
        \begin{equation*}
            R_{\tilde{T}_{n}}^{p^*}=x-r(p^*(x))\tilde{X}_{n},
        \end{equation*}
        where, under $\mathbb{P}^*$, $\tilde{X}_n$ has distribution $\bar{G}_x$ in state $x$.
    \end{lemma}
    \begin{proof}
        We use the approach of Lemma 4.8 in \citet{schmidli2007stochastic}.
        Let $t,s\geq 0$ and $B$ be a Borel set. By the definition of $\mathbb{P}^*$ and Lemma C.1 in \citet{schmidli2007stochastic} we have
        \begin{equation*}
            \mathbb{P}^*[R_{t+s}^{p^*}\in B\vert \mathcal{F}_t]=L_t^{-1}\mathbb{E}[L_{t+s}\mathds{1}_{\{R_{t+s}^{p^*}\in B\}}\vert\mathcal{F}_t]=\mathbb{E}[L_t^{-1}L_{t+s}\mathds{1}_{\{R_{t+s}^{p^*}\in B\}}\vert R_t^{p^*}],
        \end{equation*}
        where the last equality follows by the Markov property of $R^{p^*}$ under $\mathbb{P}$.
        This shows that $R^{p^*}$ is Markovian under $\mathbb{P}^*$ as well. Between the jumps, $R^{p^*}$ is deterministically given due to premium flow $c-p^*(x)$. We denote the jump intensity and the unscaled (without effect of prevention) claim size distribution under $\mathbb{P}^*$ by $\bar{\lambda}(x)$ and $\bar{G}_x$ respectively. For the proof, it only remains to determine the intensity and the distribution of the underlying claim size under $\mathbb{P}^*$.
        We start with the intensity. Let $t>0$. By the definition of $\mathbb{P}^*$,
        \begin{equation}\label{eqT1}
            \mathbb{P}^*[\tilde{T}_1>t]=\mathbb{E}[L_t\mathds{1}_{\{\tilde{T}_1>t\}}]=\mathbb{E}\left[\exp\left(-Y(R_t^{p^*}-x)-\int_{0}^t\left(\lambda(p_s^*)[M_X(Yr(p_s^*))-1]-(c-p_s^*)Y\right)ds\right)\mathds{1}_{\{\tilde{T}_1>t\}}\right].
        \end{equation}
        On the event $\{\tilde{T}_1>t\}$, $R_t^{p^*}-x=\int_{0}^t(c-p_s^*)ds$, since no retained claim occurs before time $t$. Therefore from \eqref{eqT1} we obtain
        \begin{equation*}
            \mathbb{P}^*[\tilde{T}_1>t]=\mathbb{E}\left[\exp\left(-Y\int_{0}^t(c-p_s^*)ds+\int_{0}^t\lambda(p_s^*)ds+Y\int_{0}^t(c-p_s^*)ds-\int_{0}^t\lambda(p_s^*)M_X(Yr(p_s^*))ds\right)\mathds{1}_{\{\tilde{T}_1>t\}}\right]
        \end{equation*}
        \begin{equation*}
            =\mathbb{E}\left[\exp\left(\int_{0}^t\lambda(p_s^*)ds-\int_{0}^t\lambda(p_s^*)M_X(Yr(p_s^*))ds\right)\mathds{1}_{\{\tilde{T}_1>t\}}\right].
        \end{equation*}
        Since $\tilde{T}_1>t$, the process $R_{\cdot}^{p^*}$ and therefore $p_{\cdot}^*$ are deterministic up to time $t$. Moreover $\mathbb{E}[\mathds{1}_{\{\tilde{T}_1>t\}}]=\exp(-\int_{0}^t\lambda(p_s^*)ds)$, hence we get
        \begin{align*}
            \mathbb{P}^*[\tilde{T}_1>t]&=\exp\left(\int_{0}^t\lambda(p_s^*)ds-\int_{0}^t\lambda(p_s^*)M_X(Yr(p_s^*))ds\right)\exp\left(-\int_{0}^t\lambda(p_s^*)ds\right)\\&=\exp\left(-\int_{0}^t\lambda(p_s^*)M_X(Yr(p_s^*))ds\right),
        \end{align*}
        which shows that
        \begin{equation*}
            \bar{\lambda}(x)=\lambda(p^*(x))M_X(Yr(p^*(x))).
        \end{equation*}
        The next step is to derive the claim size distribution under $\mathbb{P}^*$. Let $t\geq 0$ and $B$ be a Borel set, then
        \begin{equation*}
            \mathbb{P}^*\left[\tilde{T}_1\leq t, \tilde{X}_1\in B\right]=\mathbb{E}\left[L_t\mathds{1}_{\{\tilde{T}_1\leq t\}}\mathds{1}_{\{\tilde{X}_1\in B\}}\right]=\mathbb{E}\left[\mathbb{E}\left[L_t\mathds{1}_{\{\tilde{T}_1\leq t\}}\mathds{1}_{\{\tilde{X}_1\in B\}}\vert \mathcal{F}_{\tilde{T}_1}\right]\right]=\mathbb{E}\left[L_{\tilde{T}_1}\mathds{1}_{\{\tilde{T}_1\leq t\}}\mathds{1}_{\{\tilde{X}_1\in B\}}\right],
        \end{equation*}
        where the last equality follows by the Optional Sampling Theorem (see for instance \citet{kallenberg1997foundations}). By the law of total probability we can write
    \begin{equation*}
        =\int_{0}^t\int_{0}^\infty\exp\left(Yr(p_s^*)y-\int_{0}^s\lambda(p_v^*)[M_X(Yr(p_v^*))-1]dv\right)\mathds{1}_{B}(y)dG(y)\lambda(p_s^*)\exp\left(-\int_{0}^s\lambda(p_q^*)dq\right)ds
    \end{equation*}
    \begin{equation*}
        =\int_{0}^t\int_{0}^\infty\exp\left(Yr(p_s^*)y-\int_{0}^s\lambda(p_v^*)M_X(Yr(p_v^*))dv\right)\mathds{1}_{B}(y)dG(y)\lambda(p_s^*)ds.
    \end{equation*}
    By the definition of $\bar{\lambda}$, we can write this as
    \begin{equation*}
        =\int_{0}^t\int_{0}^\infty \lambda(p^*(x_s))\exp(Yr(p^*(x_s))y)\mathds{1}_{B}(y)dG(y)\exp\left(-\int_{0}^s\bar{\lambda}(x_v)dv\right)ds
    \end{equation*}
    \begin{equation*}
        =\int_{0}^t\int_{0}^\infty \exp(Yr(p^*(x_s))y)\mathds{1}_{B}(y)dG(y)\frac{\bar{\lambda}(x_s)}{M_X(Yr(p^*(x_s)))}\exp\left(-\int_{0}^s\bar{\lambda}(x_v)dv\right)ds,
    \end{equation*}
    where $x_s$ denotes the path of $R_{s}^{p^*}$ between $0$ and $\tilde{T}_1$, which is deterministic. This shows that the underlying unscaled claim size distribution is given by
    \begin{equation*}
        \bar{G}_x(y)=\frac{1}{M_X(Yr(p^*(x)))}\int_{0}^y\exp(Yr(p^*(x))z)dG(z).
    \end{equation*}
    \end{proof}
    \noindent
    As is common in this literature, this change of measure is very convenient for handling ruin probabilities. One can see immediately that under the measure $\mathbb{P}^*$, the drift of the controlled surplus process is negative, since
    \begin{equation}\label{psterndrift}
        (c-p^*(x))-\bar{\lambda}(x)r(p^*(x))\int_{0}^{\infty}yd\bar{G}_x(y)=-\frac{d}{dy}\Theta(y,p^*(x))\vert_{y=Y}.
    \end{equation}
    Since $\Theta(0,p^*(x))=0$ and $\Theta(Y,p^*(x))\geq 0$ as well as $\Theta$ is strictly convex in the first argument, it follows that the drift is negative. Hence we obtain, $\mathbb{P}^*[\tau<\infty]=1$, which follows by the observation
    \begin{equation*}
        \mathbb{P}^*[\tau>t]=\mathbb{E}[L_t\mathds{1}_{\{\tau>t\}}]\leq e^{Yx}\mathbb{E}[e^{-YR^{p^*}_t}\mathds{1}_{\{\tau>t\}}]\to 0,\quad \text{as } t\to\infty
    \end{equation*}
    by dominated convergence.
    Hence the measure is changed in such a way that ruin occurs with certainty under $\mathbb
    P^*$. Since $\{\tau\leq t\}\in\mathcal{F}_{\tau\wedge t}$, the optional stopping theorem provides
    \begin{equation*}
        \mathbb{P}[\tau\leq t]=\mathbb{E}^*[L_{\tau}^{-1}\mathds{1}_{\{\tau\leq t\}}]
    \end{equation*}
    and by letting $t\to\infty$, we get
    \begin{equation}\label{ruinwskunterpstern}
        \psi(x)=\mathbb{E}^*[L_{\tau}^{-1}\mathds{1}_{\{\tau<\infty\}}]=\mathbb{E}^*\left[\exp\left(YR_{\tau}^{p^*}+\int_{0}^\tau\Theta(Y,p^*(R_s^{p^*}))ds\right)\right]e^{-Yx}.
    \end{equation}
    The expression for the ruin probability derived in \eqref{ruinwskunterpstern} will be convenient for our further analysis. We will now derive a lower bound for $\psi(x)$ in the spirit of Proposition 4.9 in \citet{schmidli2007stochastic} by using \eqref{ruinwskunterpstern}. Combining this with \eqref{AbschätzungoptimaleRW}, we receive two-sided bounds.
    \begin{lemma}\label{lemmaCminus}
    It holds that $\psi(x)\geq C_{-}e^{-Yx}$, where
        \begin{equation*}
            C_{-}=\inf_{\underset{\mathbb{P}[X>v]>0}{v\geq0,}}\frac{1}{\mathbb{E}[e^{Y(X-v)}\vert X>v]}.
        \end{equation*}
    \end{lemma}
    \begin{proof}
By definition, $Y$ is the maximal adjustment coefficient. Since $\Theta(Y,p)\geq 0$ for all $p\in[0,c]$, we obtain that for any $s\in[0,\tau]$,
\begin{equation*}
    \Theta(Y,p^*(R_s^{p^*}))\geq 0.
\end{equation*}
Therefore \eqref{ruinwskunterpstern} yields 
\begin{equation}\label{ruinabschätzung4.6.}
    \psi(x)\geq \mathbb{E}^*\left[\exp(YR_{\tau}^{p^*})\right]e^{-Yx}.
\end{equation}
To find the constant $C_{-}$, we calculate a lower bound for $\mathbb{E}^*[\exp(YR_{\tau}^{p^*})]$. Fix the state $z\geq 0$ and condition on $R_{\tau-}^{p^*}=z$. 
Let $\tilde{X}$ denote the unscaled size of a claim occurring in state $z$. By Lemma \ref{lemmaPsternquant}, $\tilde{X}$ has distribution $\bar{G}_z$ under $\mathbb{P}^*$. This claim then causes ruin if and only if $r(p^{*}(z))\tilde{X}>z$ and then $R_{\tau}^{p^*}=z-r(p^*(z))\tilde{X}$. We obtain

\begin{equation*}
    \mathbb{E}^*[e^{YR_{\tau}^{p^*}}\vert R_{\tau-}^{p^*}=z]=\mathbb{E}^*\left[e^{Y(z-r(p^*(z))\tilde{X})}\vert r(p^*(z))\tilde{X}>z\right]=\frac{\mathbb{E}^*\left[e^{r(p^*(z))Y(\frac{z}{r(p^*(z))}-\tilde{X})}\mathds{1}_{\tilde{X}>\frac{z}{r(p^*(z))}}\right]}{\mathbb{P}^*\left[\tilde{X}>\frac{z}{r(p^*(z))}\right]}.
\end{equation*}
Using Lemma \ref{lemmaPsternquant}, we get
\begin{equation*}
    \mathbb{E}^*[e^{YR_{\tau}^{p^*}}\vert R_{\tau-}^{p^*}=z]=\frac{\int_{\frac{z}{r(p^*(z))}}^\infty e^{r(p^*(z))Y(\frac{z}{r(p^*(z))}-y)}d\bar{G}_z(y)}{\int_{\frac{z}{r(p^*(z))}}^\infty d\bar{G}_z(y)}=\frac{\int_{\frac{z}{r(p^*(z))}}^\infty e^{Y(r(p^*(z)))y} e^{r(p^*(z))Y(\frac{z}{r(p^*(z))}-y)}dG(y)}{\int_{\frac{z}{r(p^*(z))}}^\infty e^{Yr(p^*(z))y} dG(y)}.
\end{equation*}
\begin{equation*}
    =\frac{\int_{\frac{z}{r(p^*(z))}}^\infty e^{Yz}dG(y)}{\int_{\frac{z}{r(p^*(z))}}^\infty e^{Yr(p^*(z))y} dG(y)}=\frac{\mathbb{P}[X>\frac{z}{r(p^*(z))}]e^{zY}}{\int_{\frac{z}{r(p^*(z))}}^\infty e^{Yr(p^*(z))y} dG(y)}=\frac{\mathbb{P}[X>\frac{z}{r(p^*(z))}]}{\int_{\frac{z}{r(p^*(z))}}^\infty e^{Yr(p^*(z))y-zY} dG(y)}.
\end{equation*}

\noindent
Rewriting this with respect to conditional probabilities, we get
\begin{equation}\label{eq:letzte}
    \mathbb{E}^*[e^{YR_{\tau}^{p^*}}\vert R_{\tau-}^{p^*}=z]=\frac{1}{\mathbb{E}\left[e^{r(p^*(z))Y\left(X-\frac{z}{r(p^*(z))}\right)}\vert X>\frac{z}{r(p^*(z))}\right]}\geq \frac{1}{\mathbb{E}\left[e^{Y\left(X-\frac{z}{r(p)}\right)}\vert X>\frac{z}{r(p)}\right]}\geq C_{-}.
\end{equation}
Here $\mathbb{P}[X>z/r(p^*(z))]>0$ as otherwise no claim could cause ruin. The first inequality in \eqref{eq:letzte} follows, as $r\leq 1$. The second inequality follows by definition of $C_{-}$. Hence with \eqref{ruinabschätzung4.6.} the claim follows.
\end{proof}

\noindent
As discussed before, Lemma \ref{lemmaCminus}, together with \eqref{AbschätzungoptimaleRW}, now provides two-sided bounds on the ruin probability $\psi(x)$ for $x\geq 0$. If we combine these statements, we obtain 
\begin{equation*}
    C_{-}e^{-Yx}\leq\psi(x)\leq e^{-Yx}.
\end{equation*}
For our further analysis, we define the functions $f$ and $g$ via
\begin{equation}\label{fundgdefinition}
    f(x):=\psi(x)e^{Yx},\quad g(x):=Yf(x)-f'(x)=-e^{Yx}\psi'(x).
\end{equation}
Here, the reader should not confuse the function $f$ defined in \eqref{fundgdefinition} with the function $f$ for instance in Lemma \ref{lemma2.3}.
\\
The aim of this section is to show that $p^*(x)$ converges to $\hat{p}$ as $x\to\infty$. An important step towards this is to understand the asymptotic behavior of $f(x)$ as $x$ approaches infinity. The following lemma is a first step in this direction. The proof works in the same way as the proof of Lemma 4.10 in \citet{schmidli2007stochastic}.

\begin{lemma}\label{lemmaregularity}
    The following properties for $f$ and $g$ hold.
    \begin{enumerate}
        \item The function $g$ is bounded.
        \item Let $\zeta>0$ such that $\limsup_{x\to\infty} g(x)/Y=\zeta$, then $\limsup_{x\to\infty} f(x)=\zeta$.
        \item For any $\beta>0$, $x_0>0$ and $\varepsilon>0$ there exists an $x\geq x_0$ such that $f(y)>\zeta-\varepsilon$ for all $y\in[x-\beta,x]$.
    \end{enumerate}
\end{lemma}
\begin{proof}
    See Lemma 4.10 in \citet{schmidli2007stochastic}. The proof carries over to the present setting, since the required boundedness and monotonicity properties of the optimal ruin probability remain valid.
\end{proof}
\begin{lemma}\label{Lemmagrenzwert}
    Suppose that $C_{-}>0$. Then 
    \begin{equation*}
        \lim_{x\to\infty}\psi(x)e^{Yx}=\zeta>0,
    \end{equation*}
    where $\zeta$ is defined as in Lemma \ref{lemmaregularity}.
\end{lemma}
\begin{proof}
    The proof borrows arguments from the proof of Theorem 4.11 in \citet{schmidli2007stochastic}. 
     Let $\beta>0$, $0<\varepsilon<\zeta$. By Lemma \ref{lemmaregularity} we choose $x_0>\beta$ such that $f(y)>\zeta-\varepsilon$ for any $y\in[x_0-\beta,x_0]$. In the following we extend the function $f$ to negative arguments by setting $f(x)=e^{Yx}$ for $x<0$. This is consistent with $\psi(x)=1$ for $x<0$.
    We define the stopping time $T_{x_0}:=\inf\{t>0: R^{p^*}_t<x_0\}$ and let $x>x_0$. By \eqref{ruinwskunterpstern},
    \begin{equation*}
        f(x)=e^{Yx}\psi(x)=e^{Yx}e^{-Yx}\mathbb{E}^{*}\left[\exp\left(YR_{\tau}^{p^*}+\int_{0}^{\tau}\Theta\left(Y,p^*(R_{s}^{p^*})\right)ds\right)\right]
    \end{equation*}
    \begin{equation*}
        f(x)=\mathbb{E}^{*}\left[\exp\left(YR_{\tau}^{p^*}+\int_{0}^{\tau}\Theta\left(Y,p^*(R_{s}^{p^*})\right)ds\right)\right]=\mathbb{E}^{*}\left[\mathbb{E}^{*}\left[\exp\left(YR_{\tau}^{p^*}+\int_{0}^{\tau}\Theta\left(Y,p^*(R_{s}^{p^*})\right)ds\right)\Bigg\vert\mathcal{F}_{T_{x_0}}\right]\right].
    \end{equation*}
    We split the integral into two parts, hence
    \begin{equation*}
        f(x)=\mathbb{E}^{*}\left[\mathbb{E}^{*}\left[\exp\left(YR_{\tau}^{p^*}+\int_{T_{x_0}}^{\tau}\Theta\left(Y,p^*(R_{s}^{p^*})\right)ds\right)\exp\left(\int_{0}^{T_{x_0}}\Theta\left(Y,p^*\left(R_{s}^{p^*}\right)\right)ds\right)\Bigg\vert\mathcal{F}_{T_{x_0}}\right]\right].
    \end{equation*}
    Since the latter part is $\mathcal{F}_{T_{x_0}}$-measurable and by the strong Markov property of $R^{p^*}$, we get 
    \begin{equation}\label{ZwischenergebnisEstern}
        =\mathbb{E}^{*}\left[\exp\left(\int_{0}^{T_{x_0}}\Theta\left(Y,p^*\left(R_{s}^{p^*}\right)\right)ds\right)\mathbb{E}^{*}\left[\exp\left(YR_{\tau}^{p^*}+\int_{T_{x_0}}^{\tau}\Theta\left(Y,p^*(R_{s}^{p^*})\right)ds\right)\Bigg|R_{T_{x_0}}^{p^*}\right]\right].
    \end{equation}
    By the definition of $Y$, it holds that $\Theta(Y,p^{*}(R_s^{p^*}))\geq 0$ for any $0\leq s \leq T_{x_{0}}$. Therefore the first part of \eqref{ZwischenergebnisEstern} is greater than or equal to $1$ and we get
    \begin{equation*}
        f(x)\geq \mathbb{E}^{*}\left[\exp\left(YR_{\tau}^{p^*}+\int_{T_{x_0}}^{\tau}\Theta\left(Y,p^*(R_{s}^{p^*})\right)ds\right)\right]=\mathbb{E}^*\left[f\left(R_{T_{x_0}}^{p^*}\right)\right].
    \end{equation*}
    By the definition of $x_0$ we can lower-bound this expectation by
    \begin{equation}\label{lowerboundzetaminusepsilon}
        \mathbb{E}^*\left[f\left(R_{T_{x_0}}^{p^*}\right)\right]\geq(\zeta-\varepsilon)\mathbb{P}^*[x_0-R_{T_{x_0}}^{p^*}\leq\beta].
    \end{equation}
   We are left to show that this can be made uniformly close to $\zeta$.
   Therefore we fix the state $z\geq 0$, just before the claim occurrence. By the calculations as in the proof of Lemma \ref{lemmaCminus}, we obtain that
   \begin{equation}\label{EsterngegenCminus}
       \mathbb{E}^*\left[e^{-Y\left(r(p^*(z))\tilde{X}-a\right)}\vert r(p^*(z))\tilde{X}>a\right]\geq C_{-}
   \end{equation}
   for all $z,a\geq 0$ with $\mathbb{P}\left[r(p^*(z))\tilde{X}>a\right]>0$. We choose $h>0$ such that $e^{-Yh}\leq C_{-}/2$ and set $\rho=1-C_{-}/2<1$. By using \eqref{EsterngegenCminus} and splitting the expectation, we obtain
   \begin{equation*}
       C_{-}\leq \mathbb{P}^*\left[r(p^*(z))\tilde{X}-a\leq h\vert r(p^*(z))\tilde{X}>a\right]+e^{-Yh}.
   \end{equation*}
   Using the definition of $h$ and reformulating the inequality yields
   \begin{equation*}
       \mathbb{P}^*\left[r(p^*(z))\tilde{X}>a+h\vert r(p^*(z))\tilde{X}>a\right]\leq \rho.
   \end{equation*}
   By iterating this argument $n$ times, we get
   \begin{equation*}
       \mathbb{P}^*\left[r(p^*(z))\tilde{X}>a+nh\vert r(p^*(z))\tilde{X}>a\right]\leq \rho^n.
   \end{equation*}
   Hence for any state $x>x_0>0,$ we get
   \begin{equation*}
       \mathbb{P}^*\left[x_0-R_{T_{x_0}}^{p^*}>\beta\right]\leq \rho^{\lfloor\beta/h\rfloor}.
   \end{equation*}
   Coming back to the lower bound of $f(x)$ in \eqref{lowerboundzetaminusepsilon} yields
   \begin{equation*}
       \liminf_{x\to\infty}f(x)\geq (\zeta-\varepsilon)(1-\rho^{\lfloor\beta/h\rfloor}).
   \end{equation*}
   By letting $\beta\to\infty$ and $\varepsilon\to 0$, we obtain with $\limsup_{x\to\infty}f(x)=\zeta$ that
   \begin{equation*}
       \lim_{x\to\infty}f(x)=\zeta,
   \end{equation*}
   which proves the statement. In addition, Lemma \ref{lemmaCminus} implies that $\zeta\geq C_{-}$.
   
\end{proof}
\noindent
We are now ready to prove the main result of this section, which will give us the convergence of the optimal prevention strategy towards the level $\hat{p}$, which maximizes the adjustment coefficient. 
\begin{theorem}\label{theoremcontrolconvergence}
Under the condition $C_{-}>0$ it holds that $\lim_{x\to\infty}f'(x)=0$. If moreover $\hat{p}$ is unique (for instance under the conditions of Lemma \ref{Watersversionlemma}), then
\begin{equation*}
    \lim_{x\to\infty}p^*(x)=\hat{p}.
\end{equation*}
\end{theorem}
\begin{proof}
    For the proof we borrow arguments from Corollary 4.13 in \citet{schmidli2007stochastic}. It holds that 
    \begin{align}\label{liminffstrich}
        \liminf_{x\to\infty}f'(x)=&\liminf_{x\to\infty}\left(\psi'(x)e^{Yx}+\psi(x)Ye^{Yx}\right)=\liminf_{x\to\infty}\left(\psi(x)Ye^{Yx}-g(x)\right)\\=&\liminf_{x\to\infty}\psi(x)Ye^{Yx}-\limsup_{x\to\infty}g(x)=0,\nonumber
    \end{align}
    by Lemmata \ref{lemmaregularity} and \ref{Lemmagrenzwert}. From \eqref{HJBruin}, the HJB equation for the optimal ruin probability is given by
    \begin{equation}\label{HJBruinwdh}
        \inf_{p\in [0,c)}\left\{(c-p)\psi '(x)\\-\lambda(p)\left[\psi(x)-\int_{0}^{x/r(p)} \psi(x-r(p)y)dG(y)-\left(1-G\left(\frac{x}{r(p)}\right)\right)\right]\right\}=0.
    \end{equation}
    Now we replace $\psi(x)$ by $f(x)e^{-Yx}$ in \eqref{HJBruinwdh}, then \eqref{HJBruinwdh} is equivalent to
    \begin{align*}
        \inf_{p\in[0,c)}&\Bigg\{(c-p)\left(f'(x)e^{-Yx}-f(x)Ye^{-Yx}\right)\\&-\lambda(p)\left[f(x)e^{-Yx}-\int_{0}^{\frac{x}{r(p)}}f(x-r(p)y)e^{-Y(x-r(p)y)}dG(y)-\left(1-G\left(\frac{x}{r(p)}\right)\right)\right]\Bigg\}=0.
    \end{align*}
    By factoring $e^{-Yx}$ and rearranging terms, we obtain
    \begin{align*}
        \inf_{p\in[0,c)}&\Bigg\{\lambda(p)\left[\int_{0}^{\frac{x}{r(p)}}f(x-r(p)y)e^{Yr(p)y}dG(y)-f(x)\right]\\&-(c-p)(Yf(x)-f'(x))+\lambda(p)e^{Yx}\left(1-G\left(\frac{x}{r(p)}\right)\right)\Bigg\}=0.
    \end{align*}
    We can plug in the minimizer $p^*(x)$ of the left-hand side of the HJB equation and get
    \begin{align}\label{HJBrevisited}
        &\lambda(p^*(x))\left[\int_{0}^{\frac{x}{r(p^*(x))}}f(x-r(p^*(x))y)e^{Yr(p^*(x))y}dG(y)-f(x)\right]\\&-(c-p^*(x))(Yf(x)-f'(x))+\lambda(p^*(x))e^{Yx}\left(1-G\left(\frac{x}{r(p^*(x))}\right)\right)=0\nonumber.
    \end{align}
    We want to bound the single parts in \eqref{HJBrevisited} for large values of $x$. First, we observe that
    \begin{equation*}
        \lambda(p^*(x))\left\vert\int_{0}^{\frac{x}{r(p^{*}(x))}}f(x-r(p^*(x))y)e^{Yr(p^*(x))y}dG(y)-f(x)-\zeta(M_X(Yr(p^*(x)))-1)\right\vert
    \end{equation*}
    \begin{align*}
        =&\lambda(p^*(x))\Bigg\vert\int_{0}^{\frac{x}{r(p^{*}(x))}}\left[f(x-r(p^*(x))y)-\zeta\right] e^{Yr(p^*(x))y}dG(y)-(f(x)-\zeta)\\&+\zeta\int_{0}^{\frac{x}{r(p^*(x))}} e^{Yr(p^*(x))y}dG(y)-\zeta\int_{0}^\infty e^{Yr(p^*(x))y}dG(y)\Bigg\vert,
    \end{align*}
    which is equal to
    \begin{equation}\label{abzuschätzendeterme}
        =\lambda(p^*(x))\left\vert \int_{0}^\frac{x}{r(p^*(x))}[f(x-r(p^*(x))y)-\zeta]e^{Yr(p^*(x))y}dG(y)-(f(x)-\zeta)-\zeta\int_{\frac{x}{r(p^*(x))}}^\infty e^{Yr(p^*(x))y}dG(y) \right\vert.
    \end{equation}
    Now we estimate the terms. The last two terms in \eqref{abzuschätzendeterme} converge to $0$ for $x\to\infty$, as $f(x)\to\zeta$ and $G$ is light-tailed. For the first term in \eqref{abzuschätzendeterme}, we fix $\eta>0$ and let $a>0$ such that $|f(z)-\zeta|<\eta$ for any $z\geq a$. Then
    \begin{align*}
        &\lambda(p^*(x))\Bigg\vert\int_{0}^\frac{x}{r(p^*(x))}(f(x-r(p^*(x))y)-\zeta)e^{Yr(p^*(x))y}dG(y)\Bigg\vert\\=&\lambda(p^*(x))\Bigg\vert\int_{0}^{(x-a)/r(p^*(x))}(f(x-r(p^*(x))y)-\zeta)e^{Yr(p^*(x))y}dG(y)\\&+\int_{(x-a)/r(p^*(x))}^{x/r(p^*(x))}(f(x-r(p^*(x))y)-\zeta)e^{Yr(p^*(x))y}dG(y)\Bigg\vert.
    \end{align*}
    By the fact that in the first summand, the arguments of $f$ are greater than or equal to $a$ and for the second summand $0\leq f,\zeta\leq 1$ we get
    \begin{align*}
        &\lambda(p^*(x))\Bigg\vert\int_{0}^\frac{x}{r(p^*(x))}(f(x-r(p^*(x))y)-\zeta)e^{Yr(p^*(x))y}dG(y)\Bigg\vert\\&\leq\lambda(p^*(x))\eta \int_{0}^{(x-a)/r(p^*(x))}e^{Yr(p^*(x))y}dG(y)+\lambda(p^*(x))\int_{(x-a)/r(p^*(x))}^{x/r(p^*(x))}e^{Yr(p^*(x))y}dG(y).
    \end{align*}
    The first term is bounded by $\lambda(p^*(x))\eta M_X(Y)$. Moreover the latter part converges to $0$, as $X$ is light-tailed and $p^*(x)$ is bounded. Therefore we get the upper bound
    \begin{align}\label{dasdahalt}
        &\lambda(p^*(x))\Bigg\vert\int_{0}^\frac{x}{r(p^*(x))}(f(x-r(p^*(x))y)-\zeta)e^{Yr(p^*(x))y}dG(y)\Bigg\vert\nonumber\\&\leq \lambda(p^*(x))\eta M_X(Y)+\lambda(p^*(x))\int_{(x-a)/r(p^*(x))}^\infty e^{Yr(p^*(x))y}dG(y).
    \end{align}
    This upper bound converges to $0$ for $x\to\infty$, as we can choose $\eta$ arbitrarily small for large enough $x$ and so  $\lambda(p^*(x))\eta M_X(Y)$ vanishes, since $\lambda(p^*(x))$ is bounded. Moreover the integral term in \eqref{dasdahalt} converges to $0$ as $\lambda(p^*(x))$ is bounded and $G$ is light-tailed. Hence we can summarize that for any $\varepsilon>0$ we have
    \begin{equation}\label{ersteepsilonviertelabsch}
        \lambda(p^*(x))\left\vert\int_{0}^{\frac{x}{r(p^{*}(x))}}f(x-r(p^*(x))y)e^{Yr(p^*(x))y}dG(y)-f(x)-\zeta(M_X(Yr(p^*(x)))-1)\right\vert<\frac{\varepsilon}{4}
    \end{equation}
    for $x$ large enough.
    \\
    As a next term from \eqref{HJBrevisited}, we observe that 
    \begin{equation}\label{zweiteepsilonviertelabsch}
        (c-p^*(x))Y\vert f(x)-\zeta \vert<\frac{\varepsilon}{4}
    \end{equation}
    for $x$ large enough,  since $(c-p^*(x))Y$ is bounded and $f(x)\to \zeta$ for $x\to\infty$ by Lemma \ref{Lemmagrenzwert}. These two estimates will be needed in the following.
    \\
    By rearranging terms in \eqref{HJBrevisited} we obtain 
    \begin{align*}
        &(c-p^*(x))f'(x)=(c-p^*(x))Yf(x)\\&-\lambda(p^*(x))\left[\int_{0}^{x/r(p^*(x))}f(x-r(p^*(x))y)e^{Yr(p^*(x))y}dG(y)-f(x)\right]-\lambda(p^*(x))e^{Yx}\left(1-G\left(\frac{x}{r(p^*(x))}\right)\right).
    \end{align*}
    The last term on the right-hand side of the previous equation is obviously non-positive. Hence we obtain with the estimates in \eqref{ersteepsilonviertelabsch} and \eqref{zweiteepsilonviertelabsch},
    \begin{equation}\label{epsilonhalbeabschätzung}
        (c-p^*(x))f'(x)<-\lambda(p^*(x))\zeta(M_X(Yr(p^*(x)))-1)+\frac{\varepsilon}{4}+(c-p^*(x))Y\zeta+\frac{\varepsilon}{4}=-\zeta\Theta(Y,p^*(x))+\frac{\varepsilon}{2}
    \end{equation}
    \\
    \\
    We show that $p^*(x)$ is bounded away from $c$. By Lemma \ref{lemmaregularity}, $g$ and therefore $f'$ is bounded. Suppose there exists a sequence $(x_n)_{n\in\mathbb{N}}$ with $x_n\to\infty$ and $p^*(x_n)\to c$. Then by \eqref{epsilonhalbeabschätzung},
    \begin{equation}\label{c-psternabschätzung}
        (c-p^*(x_n))f'(x_n)<-\zeta\Theta(Y,p^*(x_{n}))+\frac{\varepsilon}{2}.
    \end{equation}
    Since $f'$ is bounded, the left-hand side converges to $0$. With $\Theta(Y,c)=\lambda(c)[M_X(r(c)Y)-1]>0$, the limit of the right-hand side is negative, which is a contradiction. Hence $p^*(x)$ is bounded away from $c$. 
    \\
    Using \eqref{epsilonhalbeabschätzung} again, we obtain that 
    \begin{equation*}
        \limsup_{x\to\infty}f'(x)\leq 0
    \end{equation*}
    and hence with \eqref{liminffstrich} we get
    \begin{equation*}
        \lim_{x\to\infty}f'(x)=0.
    \end{equation*}
    We choose $x$ large enough, such that $(c-p^*(x))\vert f'(x)\vert<\frac{\varepsilon}{2}$. Then we get 
    \begin{equation*}
        0\leq \zeta\Theta(Y,p^*(x))<\frac{\varepsilon}{2}+(c-p^*(x))\vert f'(x) \vert<\varepsilon,
    \end{equation*}
    which implies that 
    \begin{equation*}
    \lim_{x\to\infty}\Theta(Y,p^*(x))=0.
    \end{equation*}
    Hence if $\hat{p}$ is unique, then by continuity of $\Theta(Y,\cdot)$, this is only possible if $p^*(x)\to\hat{p}$ as $x\to\infty$.
    
\end{proof}
\noindent
The theorem states that if the capital of the insurer tends to $\infty$, the optimal prevention investment converges to the level at which the adjustment coefficient is maximized. That is, the optimal prevention investment converges to the level at which the decay of the ruin probability is the fastest. In the following, we will give some numerical illustrations for this.
\newpage
\section{Numerical Simulation}
\begin{figure}[H]
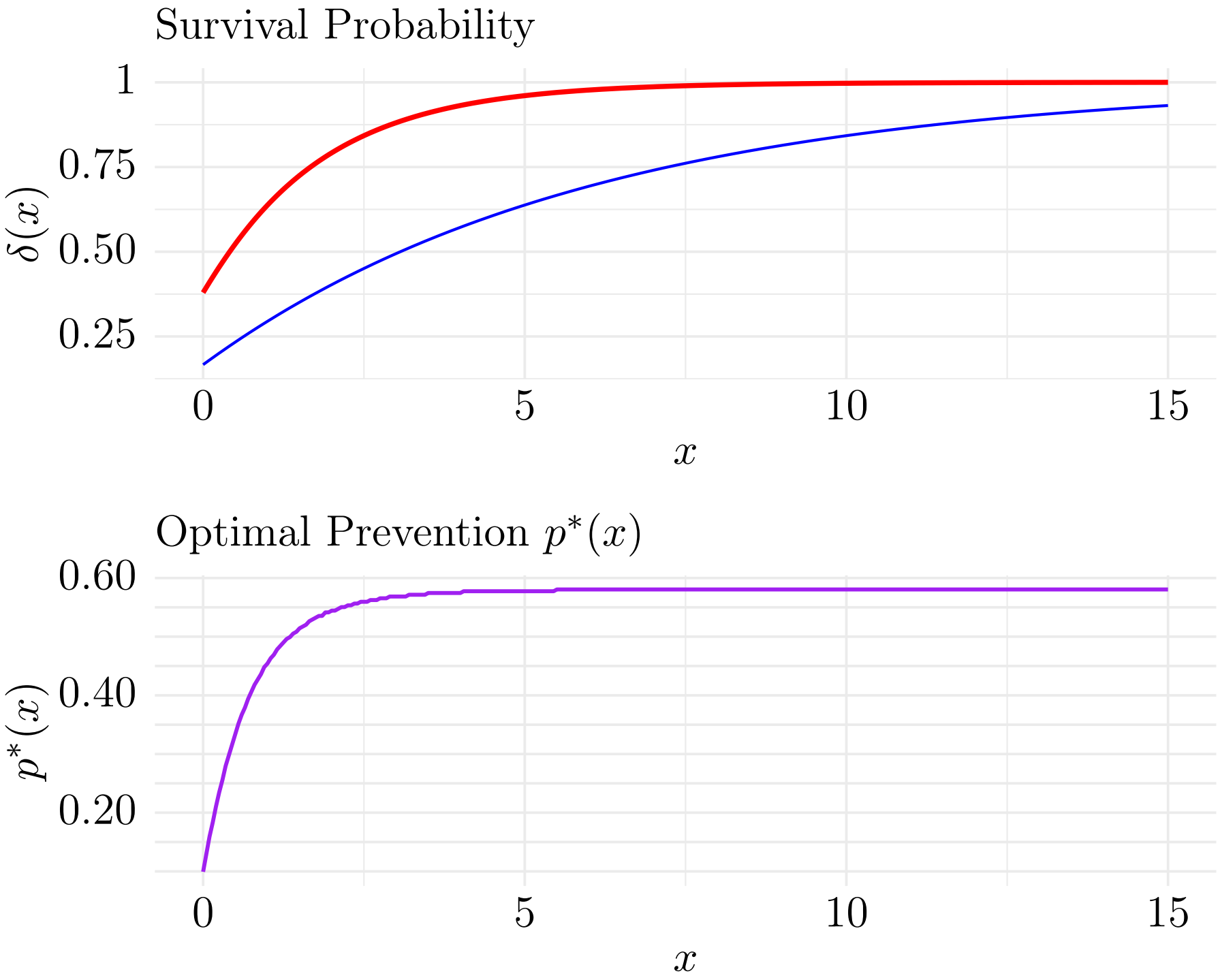

    \centering

    \caption{Optimal prevention strategy and corresponding survival probability (\textcolor{red}{red}), as well as the survival probability for $p\equiv0$ (\textcolor{blue}{blue}). $\lambda_0=1$, $c=1.2$, $X_i\sim \text{Exp}(1)$, $\lambda(p)=r(p)=\frac{1}{(p+1)}$}
    \label{ExpGrafik}
\end{figure}

\begin{figure}[H]
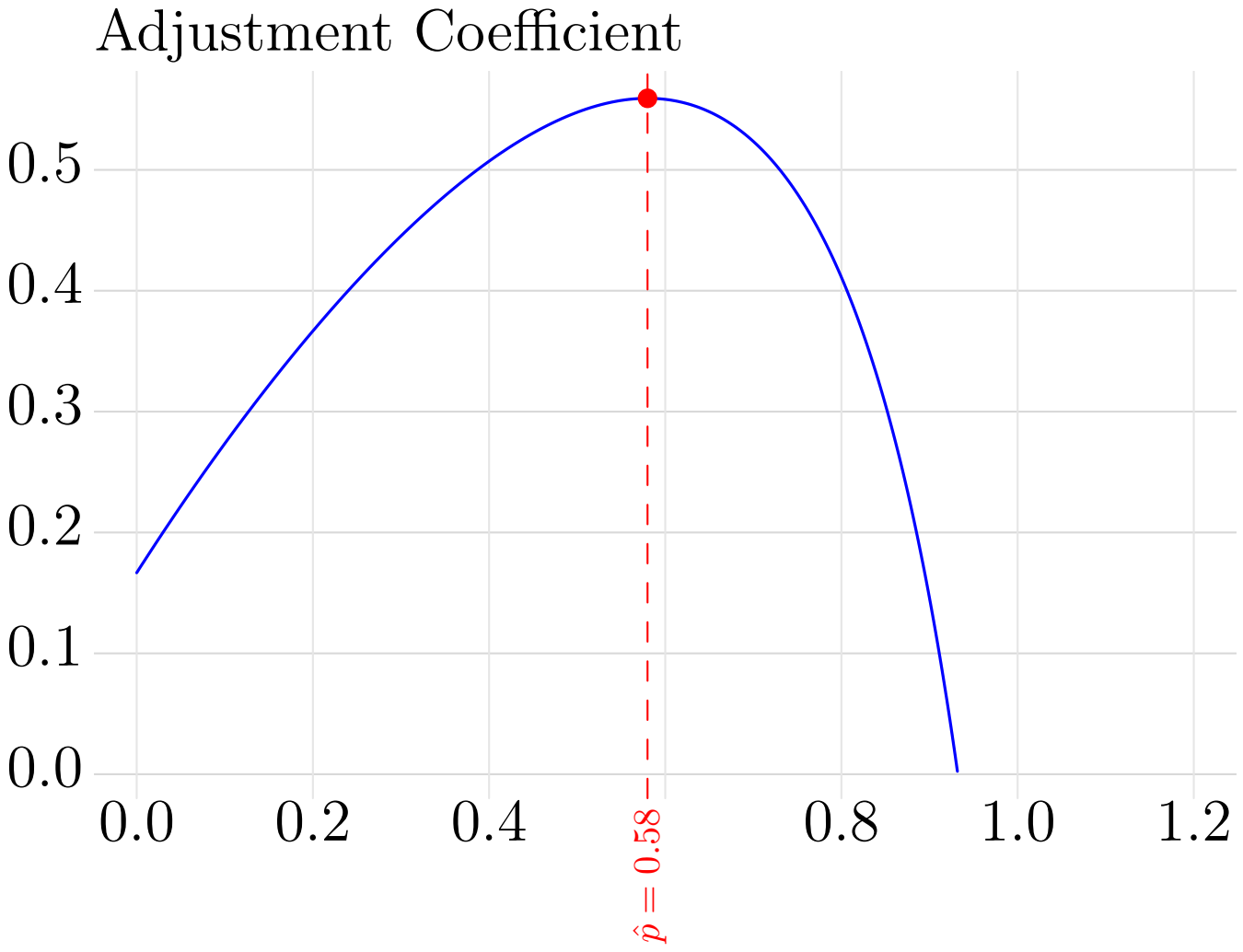

    \centering
    %
    \caption{Adjustment Coefficients $Y(p)$ for $\lambda_0=1$, $c=1.2$, $X_{i}\sim \text{Exp}(1)$, $\lambda(p)=r(p)=\frac{1}{(p+1)}$}
\label{figure adjcoeff}
\end{figure}

\noindent
The following figures show the optimal prevention strategy (feedback map) and the corresponding survival probability function, as well as the uncontrolled survival probability. Figure \ref{ExpGrafik} shows the optimal prevention investment (bottom), if $\lambda_0=1,c=1.2$, the random variables $X_i$ are i.i.d. with $X\sim \text{Exp(1)}$ and $\lambda(p)=r(p)=1/(p+1)$. One can see that the prevention investment is increasing with $p^*(0)=0.1$. This is in fact the value of the optimal prevention level in the case $r\equiv 1$ (cf. Theorem \ref{loiselequivalenttheorem}). The interpretation here is that for low surplus levels, the optimal prevention strategy is determined by the strategy that reduces the intensity in the most efficient way. Heuristically speaking, since as capital approaches zero, any positive claim is ruin causing, the reduction in the severity does not matter and the problem reduces to controlling the intensity in the most efficient way. This can also be seen immediately from the HJB equation if we set $x=0$. Moreover Figure \ref{ExpGrafik} shows that the optimal prevention level increases and stabilizes for large values of $x$ at around $0.58$. In the example, $0.58$ is the value at which the adjustment coefficient is maximized (cf. Figure \ref{figure adjcoeff}), as here the results from Section $4$ apply. 

\begin{figure}[H]
\begin{tikzpicture}[x=0.8pt,y=0.8pt]
\definecolor{fillColor}{RGB}{255,255,255}
\path[use as bounding box,fill=fillColor,fill opacity=0.00] (0,0) rectangle (433.62,361.35);
\begin{scope}
\path[clip] (  0.00,  0.00) rectangle (433.62,361.35);
\definecolor{drawColor}{RGB}{255,255,255}
\definecolor{fillColor}{RGB}{255,255,255}

\path[draw=drawColor,line width= 0.6pt,line join=round,line cap=round,fill=fillColor] (  0.00,  0.00) rectangle (433.62,361.35);
\end{scope}
\begin{scope}
\path[clip] (  5.50,180.68) rectangle (428.12,355.85);
\definecolor{fillColor}{RGB}{255,255,255}

\path[fill=fillColor] (  5.50,180.68) rectangle (428.12,355.85);
\end{scope}
\begin{scope}
\path[clip] (  5.50,  5.50) rectangle (428.12,180.68);
\definecolor{fillColor}{RGB}{255,255,255}

\path[fill=fillColor] (  5.50,  5.50) rectangle (428.12,180.68);
\end{scope}
\begin{scope}
\path[clip] ( 48.98,219.73) rectangle (421.12,327.01);
\definecolor{drawColor}{gray}{0.92}

\path[draw=drawColor,line width= 0.4pt,line join=round] ( 48.98,239.16) --
	(421.12,239.16);

\path[draw=drawColor,line width= 0.4pt,line join=round] ( 48.98,262.87) --
	(421.12,262.87);

\path[draw=drawColor,line width= 0.4pt,line join=round] ( 48.98,286.58) --
	(421.12,286.58);

\path[draw=drawColor,line width= 0.4pt,line join=round] ( 48.98,310.28) --
	(421.12,310.28);

\path[draw=drawColor,line width= 0.4pt,line join=round] (108.18,219.73) --
	(108.18,327.01);

\path[draw=drawColor,line width= 0.4pt,line join=round] (192.76,219.73) --
	(192.76,327.01);

\path[draw=drawColor,line width= 0.4pt,line join=round] (277.34,219.73) --
	(277.34,327.01);

\path[draw=drawColor,line width= 0.4pt,line join=round] (361.92,219.73) --
	(361.92,327.01);

\path[draw=drawColor,line width= 0.7pt,line join=round] ( 48.98,227.31) --
	(421.12,227.31);

\path[draw=drawColor,line width= 0.7pt,line join=round] ( 48.98,251.02) --
	(421.12,251.02);

\path[draw=drawColor,line width= 0.7pt,line join=round] ( 48.98,274.72) --
	(421.12,274.72);

\path[draw=drawColor,line width= 0.7pt,line join=round] ( 48.98,298.43) --
	(421.12,298.43);

\path[draw=drawColor,line width= 0.7pt,line join=round] ( 48.98,322.13) --
	(421.12,322.13);

\path[draw=drawColor,line width= 0.7pt,line join=round] ( 65.89,219.73) --
	( 65.89,327.01);

\path[draw=drawColor,line width= 0.7pt,line join=round] (150.47,219.73) --
	(150.47,327.01);

\path[draw=drawColor,line width= 0.7pt,line join=round] (235.05,219.73) --
	(235.05,327.01);

\path[draw=drawColor,line width= 0.7pt,line join=round] (319.63,219.73) --
	(319.63,327.01);

\path[draw=drawColor,line width= 0.7pt,line join=round] (404.20,219.73) --
	(404.20,327.01);
\definecolor{drawColor}{RGB}{178,34,34}

\path[draw=drawColor,line width= 1.4pt,line join=round] ( 65.89,224.61) --
	( 67.58,232.79) --
	( 69.28,239.64) --
	( 70.97,245.45) --
	( 72.66,250.44) --
	( 74.35,254.80) --
	( 76.04,258.64) --
	( 77.73,262.07) --
	( 79.42,265.15) --
	( 81.12,267.93) --
	( 82.81,270.47) --
	( 84.50,272.79) --
	( 86.19,274.93) --
	( 87.88,276.90) --
	( 89.57,278.73) --
	( 91.27,280.43) --
	( 92.96,282.02) --
	( 94.65,283.51) --
	( 96.34,284.90) --
	( 98.03,286.21) --
	( 99.72,287.45) --
	(101.42,288.61) --
	(103.11,289.71) --
	(104.80,290.76) --
	(106.49,291.75) --
	(108.18,292.69) --
	(109.87,293.58) --
	(111.56,294.43) --
	(113.26,295.25) --
	(114.95,296.02) --
	(116.64,296.76) --
	(118.33,297.47) --
	(120.02,298.15) --
	(121.71,298.80) --
	(123.41,299.43) --
	(125.10,300.03) --
	(126.79,300.60) --
	(128.48,301.15) --
	(130.17,301.69) --
	(131.86,302.20) --
	(133.55,302.70) --
	(135.25,303.17) --
	(136.94,303.63) --
	(138.63,304.08) --
	(140.32,304.51) --
	(142.01,304.92) --
	(143.70,305.32) --
	(145.40,305.71) --
	(147.09,306.09) --
	(148.78,306.45) --
	(150.47,306.81) --
	(152.16,307.15) --
	(153.85,307.48) --
	(155.55,307.80) --
	(157.24,308.11) --
	(158.93,308.42) --
	(160.62,308.71) --
	(162.31,309.00) --
	(164.00,309.28) --
	(165.69,309.55) --
	(167.39,309.81) --
	(169.08,310.07) --
	(170.77,310.32) --
	(172.46,310.56) --
	(174.15,310.80) --
	(175.84,311.03) --
	(177.54,311.26) --
	(179.23,311.48) --
	(180.92,311.69) --
	(182.61,311.90) --
	(184.30,312.10) --
	(185.99,312.30) --
	(187.68,312.50) --
	(189.38,312.69) --
	(191.07,312.87) --
	(192.76,313.05) --
	(194.45,313.23) --
	(196.14,313.40) --
	(197.83,313.57) --
	(199.53,313.74) --
	(201.22,313.90) --
	(202.91,314.06) --
	(204.60,314.22) --
	(206.29,314.37) --
	(207.98,314.52) --
	(209.67,314.66) --
	(211.37,314.80) --
	(213.06,314.94) --
	(214.75,315.08) --
	(216.44,315.22) --
	(218.13,315.35) --
	(219.82,315.48) --
	(221.52,315.60) --
	(223.21,315.73) --
	(224.90,315.85) --
	(226.59,315.97) --
	(228.28,316.09) --
	(229.97,316.20) --
	(231.67,316.31) --
	(233.36,316.43) --
	(235.05,316.53) --
	(236.74,316.64) --
	(238.43,316.75) --
	(240.12,316.85) --
	(241.81,316.95) --
	(243.51,317.05) --
	(245.20,317.15) --
	(246.89,317.24) --
	(248.58,317.34) --
	(250.27,317.43) --
	(251.96,317.52) --
	(253.66,317.61) --
	(255.35,317.70) --
	(257.04,317.79) --
	(258.73,317.87) --
	(260.42,317.96) --
	(262.11,318.04) --
	(263.80,318.12) --
	(265.50,318.20) --
	(267.19,318.28) --
	(268.88,318.36) --
	(270.57,318.44) --
	(272.26,318.51) --
	(273.95,318.59) --
	(275.65,318.66) --
	(277.34,318.73) --
	(279.03,318.80) --
	(280.72,318.87) --
	(282.41,318.94) --
	(284.10,319.01) --
	(285.80,319.07) --
	(287.49,319.14) --
	(289.18,319.21) --
	(290.87,319.27) --
	(292.56,319.33) --
	(294.25,319.39) --
	(295.94,319.46) --
	(297.64,319.52) --
	(299.33,319.58) --
	(301.02,319.63) --
	(302.71,319.69) --
	(304.40,319.75) --
	(306.09,319.81) --
	(307.79,319.86) --
	(309.48,319.92) --
	(311.17,319.97) --
	(312.86,320.02) --
	(314.55,320.08) --
	(316.24,320.13) --
	(317.93,320.18) --
	(319.63,320.23) --
	(321.32,320.28) --
	(323.01,320.33) --
	(324.70,320.38) --
	(326.39,320.43) --
	(328.08,320.48) --
	(329.78,320.52) --
	(331.47,320.57) --
	(333.16,320.62) --
	(334.85,320.66) --
	(336.54,320.71) --
	(338.23,320.75) --
	(339.93,320.79) --
	(341.62,320.84) --
	(343.31,320.88) --
	(345.00,320.92) --
	(346.69,320.96) --
	(348.38,321.00) --
	(350.07,321.04) --
	(351.77,321.09) --
	(353.46,321.12) --
	(355.15,321.16) --
	(356.84,321.20) --
	(358.53,321.24) --
	(360.22,321.28) --
	(361.92,321.32) --
	(363.61,321.35) --
	(365.30,321.39) --
	(366.99,321.43) --
	(368.68,321.46) --
	(370.37,321.50) --
	(372.06,321.53) --
	(373.76,321.57) --
	(375.45,321.60) --
	(377.14,321.64) --
	(378.83,321.67) --
	(380.52,321.70) --
	(382.21,321.74) --
	(383.91,321.77) --
	(385.60,321.80) --
	(387.29,321.83) --
	(388.98,321.86) --
	(390.67,321.90) --
	(392.36,321.93) --
	(394.06,321.96) --
	(395.75,321.99) --
	(397.44,322.02) --
	(399.13,322.05) --
	(400.82,322.08) --
	(402.51,322.11) --
	(404.20,322.13);
\end{scope}
\begin{scope}
\path[clip] (  0.00,  0.00) rectangle (433.62,361.35);
\definecolor{drawColor}{RGB}{0,0,0}

\node[text=drawColor,anchor=base east,inner sep=0pt, outer sep=0pt, scale=  1.12] at ( 42.68,223.45) {0.6};

\node[text=drawColor,anchor=base east,inner sep=0pt, outer sep=0pt, scale=  1.12] at ( 42.68,247.16) {0.7};

\node[text=drawColor,anchor=base east,inner sep=0pt, outer sep=0pt, scale=  1.12] at ( 42.68,270.87) {0.8};

\node[text=drawColor,anchor=base east,inner sep=0pt, outer sep=0pt, scale=  1.12] at ( 42.68,294.57) {0.9};

\node[text=drawColor,anchor=base east,inner sep=0pt, outer sep=0pt, scale=  1.12] at ( 42.68,318.28) {1.0};
\end{scope}
\begin{scope}
\path[clip] (  0.00,  0.00) rectangle (433.62,361.35);
\definecolor{drawColor}{RGB}{0,0,0}

\node[text=drawColor,anchor=base,inner sep=0pt, outer sep=0pt, scale=  1.12] at ( 65.89,205.72) {0};

\node[text=drawColor,anchor=base,inner sep=0pt, outer sep=0pt, scale=  1.12] at (150.47,205.72) {5};

\node[text=drawColor,anchor=base,inner sep=0pt, outer sep=0pt, scale=  1.12] at (235.05,205.72) {10};

\node[text=drawColor,anchor=base,inner sep=0pt, outer sep=0pt, scale=  1.12] at (319.63,205.72) {15};

\node[text=drawColor,anchor=base,inner sep=0pt, outer sep=0pt, scale=  1.12] at (404.20,205.72) {20};
\end{scope}
\begin{scope}
\path[clip] (  0.00,  0.00) rectangle (433.62,361.35);
\definecolor{drawColor}{RGB}{0,0,0}

\node[text=drawColor,anchor=base,inner sep=0pt, outer sep=0pt, scale=  1.10] at (235.05,185.40) {$x$};
\end{scope}
\begin{scope}
\path[clip] (  0.00,  0.00) rectangle (433.62,361.35);
\definecolor{drawColor}{RGB}{0,0,0}

\node[text=drawColor,rotate= 90.00,anchor=base,inner sep=0pt, outer sep=0pt, scale=  1.10] at ( 15.14,273.37) {$\delta(x)$};
\end{scope}
\begin{scope}
\path[clip] (  0.00,  0.00) rectangle (433.62,361.35);
\definecolor{drawColor}{RGB}{0,0,0}

\node[text=drawColor,anchor=base west,inner sep=0pt, outer sep=0pt, scale=  1.1] at ( 48.98,337.28) {Survival Probability};
\end{scope}
\begin{scope}
\path[clip] ( 48.98, 44.56) rectangle (421.12,151.84);
\definecolor{drawColor}{gray}{0.92}

\path[draw=drawColor,line width= 0.4pt,line join=round] ( 48.98, 58.16) --
	(421.12, 58.16);

\path[draw=drawColor,line width= 0.4pt,line join=round] ( 48.98, 94.45) --
	(421.12, 94.45);

\path[draw=drawColor,line width= 0.4pt,line join=round] ( 48.98,130.73) --
	(421.12,130.73);

\path[draw=drawColor,line width= 0.4pt,line join=round] (108.18, 44.56) --
	(108.18,151.84);

\path[draw=drawColor,line width= 0.4pt,line join=round] (192.76, 44.56) --
	(192.76,151.84);

\path[draw=drawColor,line width= 0.4pt,line join=round] (277.34, 44.56) --
	(277.34,151.84);

\path[draw=drawColor,line width= 0.4pt,line join=round] (361.92, 44.56) --
	(361.92,151.84);

\path[draw=drawColor,line width= 0.7pt,line join=round] ( 48.98, 76.31) --
	(421.12, 76.31);

\path[draw=drawColor,line width= 0.7pt,line join=round] ( 48.98,112.59) --
	(421.12,112.59);

\path[draw=drawColor,line width= 0.7pt,line join=round] ( 48.98,148.87) --
	(421.12,148.87);

\path[draw=drawColor,line width= 0.7pt,line join=round] ( 65.89, 44.56) --
	( 65.89,151.84);

\path[draw=drawColor,line width= 0.7pt,line join=round] (150.47, 44.56) --
	(150.47,151.84);

\path[draw=drawColor,line width= 0.7pt,line join=round] (235.05, 44.56) --
	(235.05,151.84);

\path[draw=drawColor,line width= 0.7pt,line join=round] (319.63, 44.56) --
	(319.63,151.84);

\path[draw=drawColor,line width= 0.7pt,line join=round] (404.20, 44.56) --
	(404.20,151.84);
\definecolor{drawColor}{RGB}{160,32,240}

\path[draw=drawColor,line width= 1.1pt,line join=round] ( 65.89, 49.43) --
	( 67.58, 72.62) --
	( 69.28, 88.99) --
	( 70.97, 99.90) --
	( 72.66,108.09) --
	( 74.35,112.86) --
	( 76.04,116.95) --
	( 77.73,121.04) --
	( 79.42,123.09) --
	( 81.12,125.14) --
	( 82.81,126.50) --
	( 84.50,128.55) --
	( 86.19,129.23) --
	( 87.88,130.59) --
	( 89.57,131.27) --
	( 91.27,132.64) --
	( 92.96,133.32) --
	( 94.65,134.00) --
	( 96.34,134.68) --
	( 98.03,134.68) --
	( 99.72,135.37) --
	(101.42,136.05) --
	(103.11,136.05) --
	(104.80,136.73) --
	(106.49,137.41) --
	(108.18,137.41) --
	(109.87,138.09) --
	(111.56,138.09) --
	(113.26,138.09) --
	(114.95,138.78) --
	(116.64,138.78) --
	(118.33,139.46) --
	(120.02,139.46) --
	(121.71,139.46) --
	(123.41,139.46) --
	(125.10,140.14) --
	(126.79,140.14) --
	(128.48,140.14) --
	(130.17,140.14) --
	(131.86,140.82) --
	(133.55,140.82) --
	(135.25,140.82) --
	(136.94,140.82) --
	(138.63,141.50) --
	(140.32,141.50) --
	(142.01,141.50) --
	(143.70,141.50) --
	(145.40,141.50) --
	(147.09,141.50) --
	(148.78,142.19) --
	(150.47,142.19) --
	(152.16,142.19) --
	(153.85,142.19) --
	(155.55,142.87) --
	(157.24,142.19) --
	(158.93,142.19) --
	(160.62,142.87) --
	(162.31,142.87) --
	(164.00,142.87) --
	(165.69,142.87) --
	(167.39,142.87) --
	(169.08,142.87) --
	(170.77,142.87) --
	(172.46,142.87) --
	(174.15,142.87) --
	(175.84,143.55) --
	(177.54,143.55) --
	(179.23,143.55) --
	(180.92,143.55) --
	(182.61,143.55) --
	(184.30,143.55) --
	(185.99,143.55) --
	(187.68,143.55) --
	(189.38,143.55) --
	(191.07,143.55) --
	(192.76,143.55) --
	(194.45,144.23) --
	(196.14,144.23) --
	(197.83,144.23) --
	(199.53,144.23) --
	(201.22,144.23) --
	(202.91,144.23) --
	(204.60,144.23) --
	(206.29,144.23) --
	(207.98,144.23) --
	(209.67,144.23) --
	(211.37,144.23) --
	(213.06,144.23) --
	(214.75,144.23) --
	(216.44,144.23) --
	(218.13,144.23) --
	(219.82,144.91) --
	(221.52,144.91) --
	(223.21,144.91) --
	(224.90,144.91) --
	(226.59,144.91) --
	(228.28,144.91) --
	(229.97,144.91) --
	(231.67,144.91) --
	(233.36,144.23) --
	(235.05,144.91) --
	(236.74,144.91) --
	(238.43,145.60) --
	(240.12,144.91) --
	(241.81,144.91) --
	(243.51,144.91) --
	(245.20,144.91) --
	(246.89,144.91) --
	(248.58,144.91) --
	(250.27,144.91) --
	(251.96,144.91) --
	(253.66,145.60) --
	(255.35,145.60) --
	(257.04,145.60) --
	(258.73,145.60) --
	(260.42,145.60) --
	(262.11,145.60) --
	(263.80,145.60) --
	(265.50,144.91) --
	(267.19,145.60) --
	(268.88,145.60) --
	(270.57,145.60) --
	(272.26,145.60) --
	(273.95,145.60) --
	(275.65,145.60) --
	(277.34,145.60) --
	(279.03,145.60) --
	(280.72,145.60) --
	(282.41,145.60) --
	(284.10,145.60) --
	(285.80,145.60) --
	(287.49,145.60) --
	(289.18,145.60) --
	(290.87,145.60) --
	(292.56,145.60) --
	(294.25,145.60) --
	(295.94,145.60) --
	(297.64,145.60) --
	(299.33,146.28) --
	(301.02,146.28) --
	(302.71,146.28) --
	(304.40,146.28) --
	(306.09,146.28) --
	(307.79,145.60) --
	(309.48,146.28) --
	(311.17,146.28) --
	(312.86,146.28) --
	(314.55,146.28) --
	(316.24,146.28) --
	(317.93,146.28) --
	(319.63,146.28) --
	(321.32,145.60) --
	(323.01,146.28) --
	(324.70,146.28) --
	(326.39,146.28) --
	(328.08,146.28) --
	(329.78,146.28) --
	(331.47,146.28) --
	(333.16,146.28) --
	(334.85,146.28) --
	(336.54,146.28) --
	(338.23,146.28) --
	(339.93,146.28) --
	(341.62,146.28) --
	(343.31,146.28) --
	(345.00,146.28) --
	(346.69,146.28) --
	(348.38,146.28) --
	(350.07,146.28) --
	(351.77,146.28) --
	(353.46,146.28) --
	(355.15,146.28) --
	(356.84,146.28) --
	(358.53,146.28) --
	(360.22,146.96) --
	(361.92,146.96) --
	(363.61,146.96) --
	(365.30,146.96) --
	(366.99,146.96) --
	(368.68,146.96) --
	(370.37,146.96) --
	(372.06,146.96) --
	(373.76,146.96) --
	(375.45,146.96) --
	(377.14,146.96) --
	(378.83,146.96) --
	(380.52,146.96) --
	(382.21,146.96) --
	(383.91,146.96) --
	(385.60,146.96) --
	(387.29,146.96) --
	(388.98,146.96) --
	(390.67,146.96) --
	(392.36,146.96) --
	(394.06,146.96) --
	(395.75,146.96) --
	(397.44,146.96) --
	(399.13,146.96) --
	(400.82,146.96) --
	(402.51,146.96) --
	(404.20,146.96);
\end{scope}
\begin{scope}
\path[clip] (  0.00,  0.00) rectangle (433.62,361.35);
\definecolor{drawColor}{RGB}{0,0,0}

\node[text=drawColor,anchor=base east,inner sep=0pt, outer sep=0pt, scale=  1.12] at ( 42.68, 72.45) {0.4};

\node[text=drawColor,anchor=base east,inner sep=0pt, outer sep=0pt, scale=  1.12] at ( 42.68,108.73) {0.6};

\node[text=drawColor,anchor=base east,inner sep=0pt, outer sep=0pt, scale=  1.12] at ( 42.68,145.01) {0.8};
\end{scope}
\begin{scope}
\path[clip] (  0.00,  0.00) rectangle (433.62,361.35);
\definecolor{drawColor}{RGB}{0,0,0}

\node[text=drawColor,anchor=base,inner sep=0pt, outer sep=0pt, scale=  1.12] at ( 65.89, 30.54) {0};

\node[text=drawColor,anchor=base,inner sep=0pt, outer sep=0pt, scale=  1.12] at (150.47, 30.54) {5};

\node[text=drawColor,anchor=base,inner sep=0pt, outer sep=0pt, scale=  1.12] at (235.05, 30.54) {10};

\node[text=drawColor,anchor=base,inner sep=0pt, outer sep=0pt, scale=  1.12] at (319.63, 30.54) {15};

\node[text=drawColor,anchor=base,inner sep=0pt, outer sep=0pt, scale=  1.12] at (404.20, 30.54) {20};
\end{scope}
\begin{scope}
\path[clip] (  0.00,  0.00) rectangle (433.62,361.35);
\definecolor{drawColor}{RGB}{0,0,0}

\node[text=drawColor,anchor=base,inner sep=0pt, outer sep=0pt, scale=  1.10] at (235.05, 15.22) {$x$};
\end{scope}
\begin{scope}
\path[clip] (  0.00,  0.00) rectangle (433.62,361.35);
\definecolor{drawColor}{RGB}{0,0,0}

\node[text=drawColor,rotate= 90.00,anchor=base,inner sep=0pt, outer sep=0pt, scale=  1.10] at ( 15.14, 98.20) {$p^*(x)$};
\end{scope}
\begin{scope}
\path[clip] (  0.00,  0.00) rectangle (433.62,361.35);
\definecolor{drawColor}{RGB}{0,0,0}

\node[text=drawColor,anchor=base west,inner sep=0pt, outer sep=0pt, scale=  1.1] at ( 48.98,162.10) {Optimal Prevention $p^*(x)$};
\end{scope}
\end{tikzpicture}

\caption{Optimal prevention strategy and corresponding survival probability for $\lambda_0=1$, $c=1.5$, $X_{i}\sim \text{Par(2)}$, $\lambda(p)=r(p)=\frac{1}{p+1}$}
\label{pareto}
\end{figure}
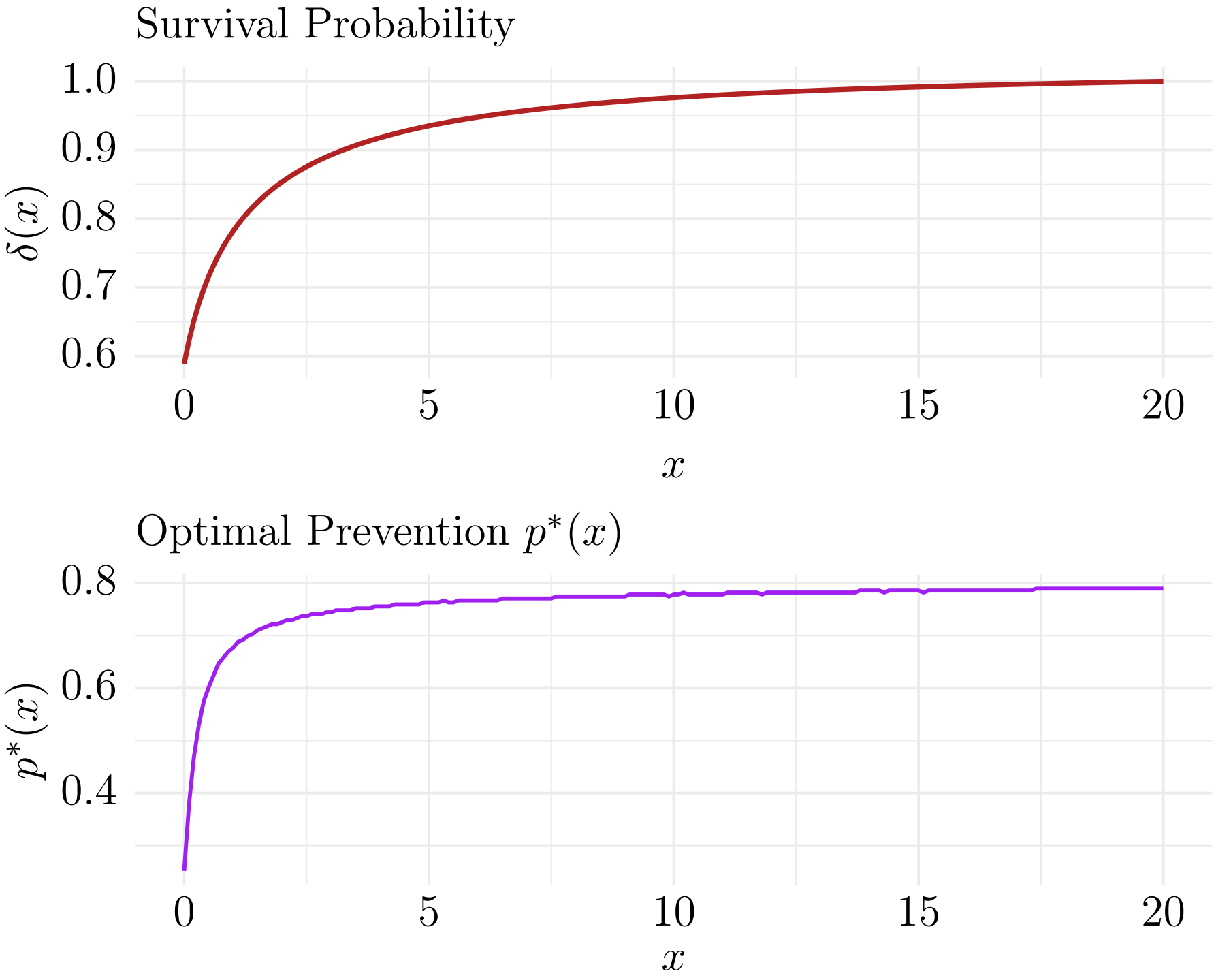

\noindent
Figure \ref{pareto} shows a situation similar to that of Figure \ref{ExpGrafik}, but in a heavy-tailed regime. In the case of Figure \ref{pareto}, the parameters are $\lambda_0=1$, $c=1.5$, $\lambda(p)=r(p)=1/(p+1)$ with $X_{i}\sim \text{Par(2)}$, i.e. $G(x)=1-(1+x)^{-2}$ in this case. The survival probability converges much more slowly towards $1$ than in the case of exponentially distributed losses. In the plot, $\delta(20)$ was normalized to $1$ due to computational constraints. However, by the homogeneity of the HJB equation, this normalization does not affect $p^*$ and only rescales $\delta$ by a constant factor close to one. In this case, too, one might expect from the plot, the optimal feedback strategy to converge towards approximately $0.8$. However, due to the heavy-tailed nature of the losses $(X_i)_{i\in\mathbb{N}}$, this case is not covered in Section $4$. It seems reasonable to assume that the limit in this case is determined by 
\begin{equation*}
    \argmin_{p\in[0,c)}\frac{\lambda(p)r(p)^2}{(c-p-\lambda(p)r(p))^+},
\end{equation*}
if it exists.
Furthermore, in the case of regularly varying claims $(X_i)_{i\in\mathbb{N}}$ with index $\alpha>1$ in general, we conjecture that the limit, provided it is unique, is determined by 
\begin{equation*}
    \argmin_{p\in[0,c)}\frac{\lambda(p)r(p)^\alpha}{(c-p-\lambda(p)\mathbb{E}[X_1]r(p))^+}.
\end{equation*}
This is left for further research (see also \citet{schmidli2007stochastic} Section 4.3). In the case of Figure \ref{pareto}, $p^*(0)=0.25$ again, which is justified in the same way as in Figure \ref{ExpGrafik}. The stabilization of the optimal strategy occurs significantly more slowly here than in the exponential case.
\newpage
\noindent
Figure \ref{Figurereinsurancemimik} shows the optimal prevention strategy (bottom), the corresponding optimal survival probability (red) and the survival probability in the uncontrolled case, i.e. where $p \equiv 0$ (blue). The model parameters in this situation are $\lambda_0=1$, $c = 1.5$, $X_i\sim \text{Exp}(1)$, $\lambda(p)\equiv\lambda_0$ and $r(p) = 1-\frac{p}{1.7}$. The model parameters are chosen precisely so that the optimization problem is equivalent to an optimal proportional reinsurance problem. In the optimal proportional reinsurance problem, this means that the primary insurer prices according to the expected value principle with a safety loading of $\eta=0.5$, i.e. $c=\lambda_0\mathbb{E}[X_1](1+\eta)$. The reinsurer prices with a safety loading of $0.7$. Consequently, one obtains the same strategy in terms of prevention as the one obtained in the optimal proportional reinsurance model in terms of reinsurance (see Figure 2 in \citet{schmidli2001optimal}).
\newpage
\begin{figure}[H]
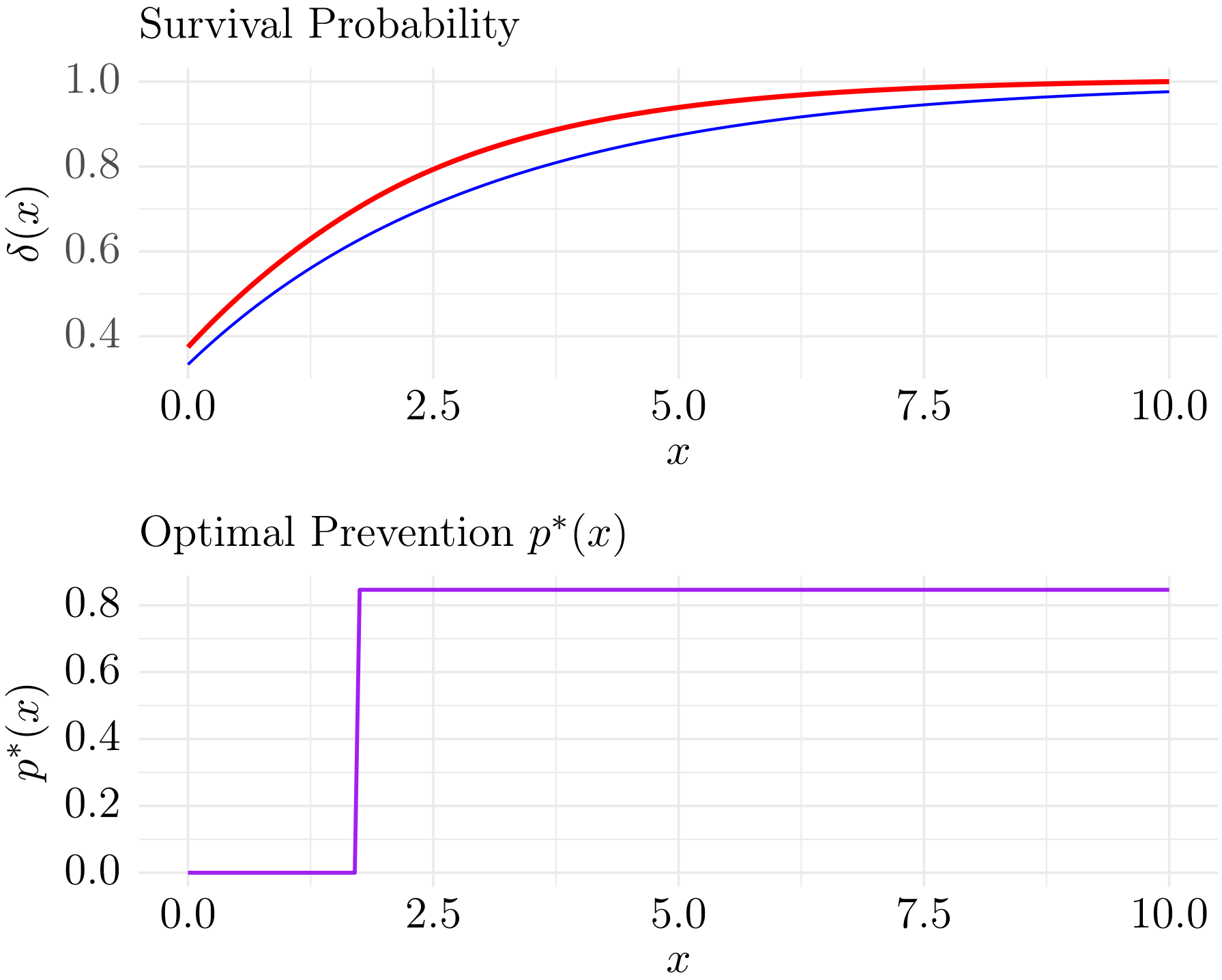



\caption{Optimal prevention strategy and corresponding survival probability, as well as the survival probability for $p \equiv 0$. $\lambda_0=1$, $c=1.5$, $X_i\sim \text{Exp}(1)$, $\lambda(p)\equiv\lambda_0$, $r(p):=1-\frac{p}{1.7}$ ($r$ restricted to the domain $[0,c)$)}
\label{Figurereinsurancemimik}
\end{figure}
\noindent
Our final example is one in which $r \equiv 1$. This case was already examined in more detail in Section 3. In Section 3, we showed that the optimal strategy in this case is constant in the capital and is defined by the expressions from Theorem \ref{loiselequivalenttheorem}.
In Figure \ref{figurerkonstant1vielegraphen}, the parameters are chosen as $\lambda_0=1$, $c=1.5$, $X_i\sim \text{Exp}(1)$, $r\equiv 1$ and $\lambda(p)=\frac{1}{(p+1)^k}$ for $k\in\{1,\dots,5\}$. The optimal prevention strategy increases as $k$ increases. This can be verified directly using Theorem \ref{loiselequivalenttheorem}. This is also intuitive, as prevention becomes increasingly efficient as $k$ increases, and it is therefore worthwhile to invest more money in prevention. Thanks to the efficient prevention mechanism for large values of $k$, the survival probability also increases, so that for $k=5$ it is already very close to $1$ for any initial capital $x$.
\newpage
\begin{figure}[H]
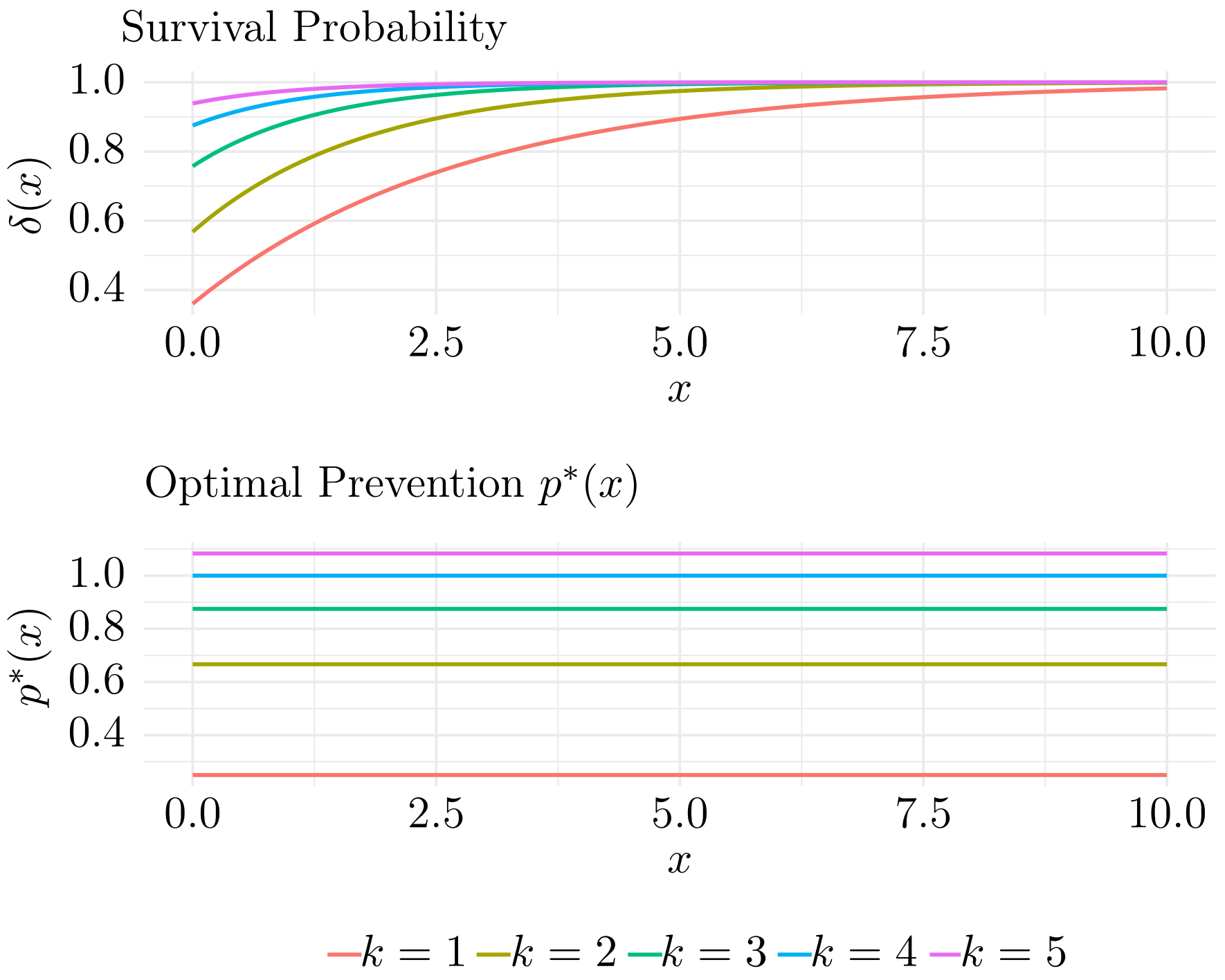



\caption{Optimal prevention strategies and corresponding survival probabilities for $\lambda_0=1$, $c=1.5$, $X_{i}\sim\text{Exp}(1)$, $r\equiv 1$, $\lambda(p)=\frac{1}{(p+1)^k}$}
\label{figurerkonstant1vielegraphen}
\end{figure}
\section{Concluding Remarks}
\noindent
In this paper we have developed a model of dynamic prevention in a classical Cramér-Lundberg framework. We embedded the model in a stochastic control framework and showed that the associated HJB equation with the desired boundary condition has a unique solution. We also proved a verification theorem. The optimal dynamic prevention investment was identified as a control in feedback form (see Lemma \ref{lemma2.3} and Theorem \ref{Verification}). In a situation where the investment in prevention affects only the intensity of the loss, but not the size of the loss, the optimal prevention investment could be explicitly determined. In this case, the strategy is constant, that is, it does not depend on the insurer’s available capital (see Theorem \ref{loiselequivalenttheorem}). This strategy was also found in the static model of \citet{gauchon2020optimal} and was extended to the dynamic model in this paper. In particular, unlike in the case where the claim size is also reduced through prevention, adjusting prevention dynamically brings no gain in terms of minimizing ruin risk, if prevention only lowers the claim frequency. Furthermore, in Section $4$, we showed under mild assumptions that in the case of light-tailed loss distributions, the optimal prevention investment converges to the constant strategy that maximizes the adjustment coefficient (see Theorem \ref{theoremcontrolconvergence}). This convergence depends on whether the maximizer of the adjustment coefficient is unique. Under very mild conditions on the functions $\lambda$ and $r$, we were able to derive a criterion for this uniqueness (see Lemma \ref{Watersversionlemma}). In the numerical section, we illustrated the optimal dynamic investment into prevention across various scenarios. They show that, as soon as prevention also reduces claim sizes, the optimal strategy depends on the surplus, which distinguishes our setting from static and frequency-only models of prevention. Among other interesting graphics, we were also able to reproduce the numerical results from \citet{schmidli2001optimal} by appropriately selecting the functions $\lambda$ and $r$, since the optimal proportional reinsurance model presented in \citet{schmidli2001optimal} is embedded in our model. For further research, it would be interesting to extend the convergence of the optimal strategy to the heavy-tailed case as well. 
\\
\\
\textbf{Acknowledgements.} 
Financial support by the German Research Foundation (DFG) [RTG 2865/1 - 492988838] is gratefully acknowledged. We thank the participants of the 13th Conference on Actuarial Science and Finance on Samos and the 1st Future Actuarial Research Workshop at Schloss Reisensburg for helpful comments and fruitful discussions.

\section{References}
\nocite{*}
\printbibliography[heading=none, sorting=nyt]

 \end{document}